\documentclass[
  aps,
  pra,
  twocolumn,
  superscriptaddress,
  amsmath,
  amssymb,
  floatfix,
  nofootinbib
]{revtex4-2}

\usepackage{graphicx}
\usepackage{bm}
\usepackage{color}
\usepackage{xcolor}
\usepackage{braket}      % \ket, \bra, \braket, \Braket
\usepackage{siunitx}
\usepackage{dsfont}
\usepackage[
    colorlinks=true,
    citecolor=blue,
    linkcolor=blue,
    urlcolor=blue
]{hyperref}
\usepackage{float}
\usepackage{multirow}
\usepackage{booktabs}

\begin{document}

\title{Disorder-Sensitive Collective Fluorescence in Coupled Emitter Arrays}

\author{D. E. Maison}
\author{Z. A. Sominski}
\author{O. Eliash}
\author{M. Haller}
\author{C. Mechel}
\author{A. Gorlach}
\author{I. Kaminer}
\email{kaminer@technion.ac.il}
\affiliation{Technion -- Israel Institute of Technology, Haifa 3200003, Israel}

\begin{abstract}
    Energy disorder shapes the optical response of interacting emitter ensembles, with the disorder width limiting collective emission effects such as superradiance. 
    We show that the distribution shape, not only the width, governs collective emission:
    In the initial transient, rare, strongly detuned emitters in the distribution tail determine whether stronger coupling speeds up or slows down emission, with Cauchy as the boundary. 
    At later times, we find a common $t^{-3/2}$ decay. 
    An isolated-pair estimate links its amplitude to coupling strength and the density of nearly resonant neighbors.
\end{abstract}

\maketitle

\textit{Introduction.}
Ensembles of emitters coupled to a common electromagnetic field exhibit collective optical behavior, including superradiance and subradiance~\cite{dicke1954:coherence, bonifacio1975:cooperative, gross1982:superradiance, guerin2016:subradiance}, cooperative frequency shifts~\cite{scully2009:collective, rohlsberger2010:collective, keaveney2012:cooperative}, and collective resonance fluorescence~\cite{agarwal1977:collective}.
When the emitters interact coherently, inter-emitter coupling reorganizes the radiative modes into bright and dark states~\cite{lehmberg1970:radiaton, sutherland2016:collective, ruostekoski2023:cooperative, asenjoGarcia2017:exponential, tziperman2025:nonlinear},
as observed in superradiant and superfluorescent emission
across atomic, molecular, and solid-state platforms~\cite{scheibner2007:superradiance, findik2021:high, raino2018:superfluorescence, reitz2022:cooperative, daggett2026:manyBody, petrosyan2021:collective}.
Collective dynamics reflects the interplay of interactions, geometry, and inevitable disorder~\cite{orrit1986:quantumMechanicalModel, wang1993:radiative, temnov2005:superradiance, celardo2014:cooperative, gonzalez-ballestero2016:uncoupled, chen2022:interplay, masson2022:universality}.
A common form is on-site energy disorder: variations in emitter transition energies caused by local fields, structural imperfections, and differences in emitter composition~\cite{remacle1998:networks, talapin2009:prospects}.
This disorder mixes bright and dark modes and gives
dark excitations finite radiative strength~\cite{biella2013:subradiant, giusteri2016:optimal, zhang2019:theory, sheremet2023:waveguide, leppenen2026:persistent}.
Disorder also reshapes oscillator-strength statistics~\cite{lifshitz1964:energy, malyshev1995:hidden, malyshev2001:statistics} and competes with collective coupling in sustaining inter-site coherence~\cite{norcia2018:cavityMediated, gorlach2025:supercoherence}.

On-site disorder is often modeled by a Gaussian, Cauchy, or uniform distribution with a tunable width~\cite{fidder1991:optical, spano2005:modeling, kropf2016:effective, schwennicke2024:extracting}.
However, many disorder-induced effects depend on finer details of the distribution, particularly its asymptotic tail decay, which sets how often rare emitters detuned far beyond the typical width occur.
Such heavy-tailed distributions arise in solids with dilute defects or strain centers~\cite{stoneham1969:shapes, malkin2017:distribution}, in trapped cold atoms~\cite{sagi2011:motional}, and in molecular aggregates~\cite{merdasa2014:single, rancova2017:origin}.
In excitonic systems, the disorder tails determine how coupling affects the absorption linewidth: coupling narrows it for Gaussian disorder, leaves it unchanged for Cauchy disorder~\cite{knapp1984:lineshapes, eisfeld2006:absorption, vlaming2009:localization}, and broadens it for L\'evy disorder with tails heavier than Cauchy~\cite{eisfeld2010:excitons, mobius2014:onedimensional, werpachowska2012:comment, eisfeld2012:reply}.
Similarly, in ensembles strongly coupled to a cavity, tails lighter than Cauchy allow collective coupling to narrow the polariton linewidth toward its homogeneous limit ~\cite{houdre1996:vacuumField, kurucz2011:spectroscopic, diniz2011:strongly, krimer2014:nonMarkovian, putz2014:protecting}; for Cauchy disorder, the linewidth remains coupling-independent~\cite{diniz2011:strongly, gera2022:exact}.
The shape of the disorder distribution can thus reverse the role of coupling, turning suppression of disorder-induced effects into enhancement.
Such distribution-controlled behavior has been studied mainly in the frequency domain.
Collective emission, however, is often measured in the time domain; a hallmark example being superfluorescence from perovskite nanocrystal superlattices~\cite{raino2018:superfluorescence}, where disorder emerges from the nanocrystal size dispersion~\cite{protesescu2015:nanocrystals}.
It remains unclear how the disorder distribution shapes the temporal profile of collective fluorescence.

Unlike a linewidth, the fluorescence intensity is a time-resolved signal shaped by the competition of three processes: collective radiative decay, coherent coupling between emitters, and on-site disorder.
Its temporal profile thus reveals how the disorder distribution shapes each stage of the emission, capturing features of the emission pulse that the spectral width alone cannot resolve.
The excitation is generally not confined to the bright state but also populates the dark manifold, as after incoherent excitation~\cite{rubies-bigorda2023:dynamic, kim2025:cavity, katznelson2026:superfluorescent, zaffalon2026:radiation}.
The initially dark population can then radiate through disorder-induced bright--dark mixing.
Such dark-state emission lies beyond the frequency-domain properties which concern the bright excitation.
Fluorescence is therefore a probe of the dark manifold: the rate at which excitation leaks out of it is set by how disorder distributes oscillator strength among the dark states.

Here we show how the distribution of emitter energies and inter-emitter coupling shape the dynamics of collective fluorescence. 
The initial transient is dominated by the distribution tail, that is, by rare, strongly detuned emitters: stronger coupling lowers the fluorescence intensity for tails lighter than Cauchy but raises the intensity for heavier tails.
At later times, the fluorescence intensity reveals a universal power law $t^{-3/2}$, regardless of the disorder distribution. 
This extends the scaling of population decay in an ordered chain~\cite{henriet2019:critical} to disordered systems. 
We also derive a closed-form expression for the fluorescence prefactor in terms of the coupling strength and the disorder.
We find both the transient reversal and the later-time power law in ensembles of coherently coupled emitters in 1D, 2D, and 3D initialized in the maximally mixed single-excitation state, which has no initial inter-site coherence.
A few-step Lie--Trotter approximation~\cite{trotter1959:on, suzuki1976:generalized} relates the transient reversal to the characteristic function of the on-site energies, while an isolated-pair approximation estimates the prefactor of the fluorescence tail. 
Our disorder-averaged simulations reproduce both trends.

\begin{figure*}
    \centering
    \includegraphics[trim=0mm 20mm 0mm 3mm, clip,width=\linewidth]{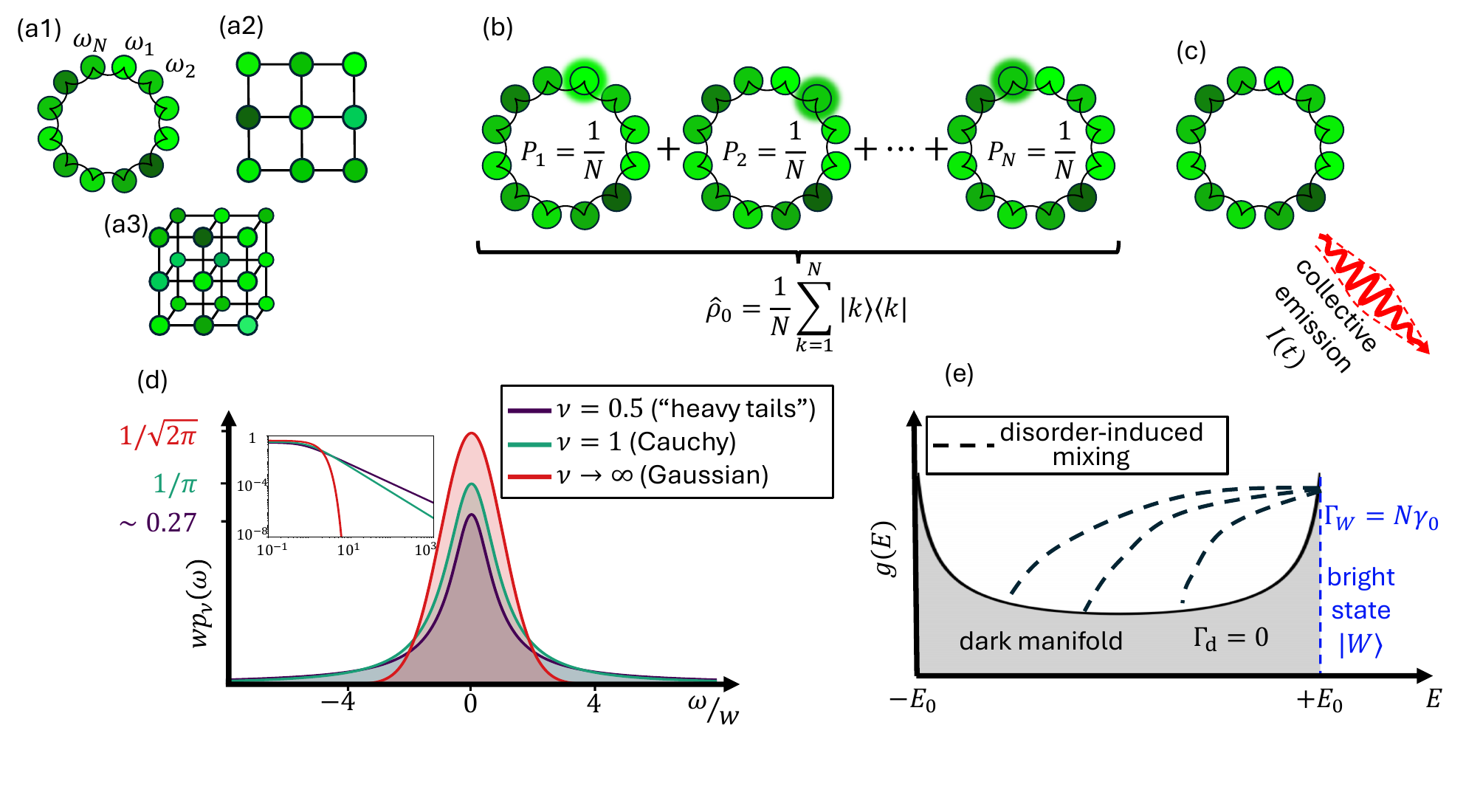}
    \caption{
        \textbf{Collective fluorescence from an ensemble with energy disorder.}
        (a1)--(a3) Hypercubic lattices in one, two, and three dimensions with nearest-neighbor coupling $V$ and periodic boundary conditions (drawn for the chain); colors indicate random transition-frequency detunings $\omega_k$. 
        Panels (b), (c), and (e) are drawn for the one-dimensional chain.
        (b) The initial state is an incoherent mixture of the $N$ site-localized single-excitation states, each with probability $P_k\!=\!1/N$: $\hat{\rho}_0\!=\! N^{-1}\!\sum_{k=1}^{N}\!\ket{k}\!\bra{k} = \mathds{1}_N/N$.
        (c) Subsequent evolution under coherent coupling, energetic disorder, and collective radiative decay produces single-photon fluorescence with intensity $I(t)$.
        (d) Dimensionless disorder distributions $wp_\nu(\omega)$ versus $\omega/w$ for $\nu\!=\!0.5$ (heavier than Cauchy), $\nu\!=\!1$ (Cauchy), and $\nu\!\to\!\infty$ (Gaussian), at the same $w$.
        The inset shows the same distributions for positive detunings on logarithmic axes, highlighting their different tails.
        (e) Density of states $g(E)$ of the disorder-free one-dimensional periodic chain in the thermodynamic limit,  with band edges at $\pm E_0$, $E_0\!=\!2V$, for $V\!>\!0$.
        The symmetric bright state $\ket{W}$ lies at $E=E_0$ and has decay rate $\Gamma_W\!=\!N\gamma_0$, while all other  eigenstates of $\hat{H}_{\mathrm{int}}$ form the dark manifold with $\Gamma_{\mathrm{d}}\!=\!0$.
        Dashed curves indicate disorder-induced mixing, through which otherwise dark excitations acquire radiative strength.
    }
    \label{fig1:concept_figure}
\end{figure*}

\textit{Theory.}
We consider $N$ coupled two-level emitters with energy disorder and collective radiative decay.
In a frame rotating at the reference transition frequency $\omega_{\mathrm{ref}}$, with $\omega_k$ denoting the energy detuning of emitter~$k$ from the reference frequency $\omega_{\mathrm{ref}}$, the single-excitation evolution is governed by the effective Hamiltonian~\cite{lehmberg1970:radiaton,gross1982:superradiance}
\begin{align} \label{eq:Heff}
    \hat H_{\mathrm{eff}}
    &=
    \hat H_{\mathrm{dis}}
    +
    \hat H_{\mathrm{int}}
    -
    \frac{i}{2}\hat{\Gamma}
    \nonumber\\
    &=
    \sum_k \omega_k |k\rangle\langle k|
    +
    \sum_{k\ne l} V_{kl}|k\rangle\langle l|
    -
    \frac{iN\gamma_0}{2}|W\rangle\langle W|.
\end{align}
$|k\rangle$ denotes an excitation localized on emitter~$k$, $|W\rangle\!=\!N^{-1/2}\!\sum_k|k\rangle$ is the symmetric Dicke bright state, and $\gamma_0$ is the individual-emitter decay rate.
In the fully collective (Dicke) limit, all decay-matrix elements are equal, $\Gamma_{kl}\!=\!\gamma_0$, so $\hat{\Gamma}$ has eigenvalue $\Gamma_W\!=\!N\gamma_0$ for the bright state and $\Gamma_{\mathrm{d}}\!=\!0$ throughout the orthogonal dark manifold.
We take nearest-neighbor coupling on hypercubic lattices with periodic boundary conditions [Fig.~\ref{fig1:concept_figure}(a1)--(a3)], setting $V_{kl}\!=\!V$ for neighboring sites and zero otherwise.
This coupling preserves the bright and dark subspaces: $|W\rangle$ is an eigenstate of $\hat H_{\rm int}$ with energy $E_0=2dV$ on a $d$-dimensional lattice with isotropic interaction.

We take the initial state to be the maximally mixed state
$\hat\rho_0\!=\!\mathds{1}_N/N$ in the single-excitation subspace~[Fig.~\ref{fig1:concept_figure}(b)].
It represents equally probable localized excitations, which can arise from local energy deposition or nonradiative relaxation~\cite{kim2025:cavity, katznelson2026:superfluorescent, zaffalon2026:radiation}.
The bright state $\ket{W}$ carries only $1/N$ of the initial population, and disorder allows initially dark excitations to radiate by mixing them with $\ket{W}$.
Despite lacking initial coherence, the fluorescence of the ensemble [Fig.~\ref{fig1:concept_figure}(c)] is determined  by the effective bright-state survival amplitude, or autocorrelation function, 
$S_{\mathrm{eff}}(t) =\langle W|e^{-i\hat H_{\mathrm{eff}}t}| W \rangle$ for any disorder realization (see Supplemental Material):
\begin{equation} \label{eq:intensity_as_integral}
    I(t)
    =
    \gamma_0\left[
        1 
        - 
        N\gamma_0\int_{0}^{t} |S_{\mathrm{eff}}(\tau)|^2\,d\tau
    \right].
\end{equation}
Thus, stabilizing the bright state suppresses fluorescence during the initial transient by limiting the excitation transfer from the dark manifold into the radiative channel.

To vary the disorder distribution continuously, we use the Student’s $t$ family~\cite{johnson1995:continuous}:
\begin{equation} \label{eq:student_distribution}
    p_\nu(\omega)
    =
    \frac{\Gamma_{\mathrm{E}}\!\left((\nu+1)/2\right)}
         {\sqrt{\pi\nu}\,w\,
          \Gamma_{\mathrm{E}}\!\left(\nu/2\right)}
    \left(
        1+\frac{\omega^2}{\nu w^2}
    \right)^{-(\nu+1)/2},
\end{equation}
where $\Gamma_{\mathrm{E}}(x)$ is the Euler gamma function.
The parameter $w$ sets the width, while $\nu$ controls the asymptotic decay: $p_\nu(\omega)\!\propto\!|\omega/w|^{-(\nu+1)}$ for $|\omega|\!\gg\! w$.
The family interpolates continuously between disorder with tails heavier than Cauchy ($\nu\!<\!1$) and a Gaussian distribution  ($\nu\!\to\!\infty$) [Fig.~\ref{fig1:concept_figure}(d)].
In particular, $\nu\!=\!1$ gives the Cauchy distribution, which, as we show below, marks the boundary between two regimes of disorder-dependent dynamics.

Figure~\ref{fig1:concept_figure}(e) sketches the bright–dark mixing on the density of states $g(E)$ of the disorder-free one-dimensional chain. 
For $V>0$, the bright state $|W\rangle$, with decay rate $\Gamma_W = N\gamma_0$, lies at the upper band edge $E_0 = 2V$, where $g(E)$ has a van Hove singularity. 
Disorder mixes the bright state with the dark manifold ($\Gamma_d = 0$) formed by the remaining eigenstates of $\hat H_{\rm int}$, which thereby acquire radiative strength.

\begin{figure*}
    \centering
    \includegraphics[trim=0mm 0mm 0mm 0mm, clip,width=\linewidth]{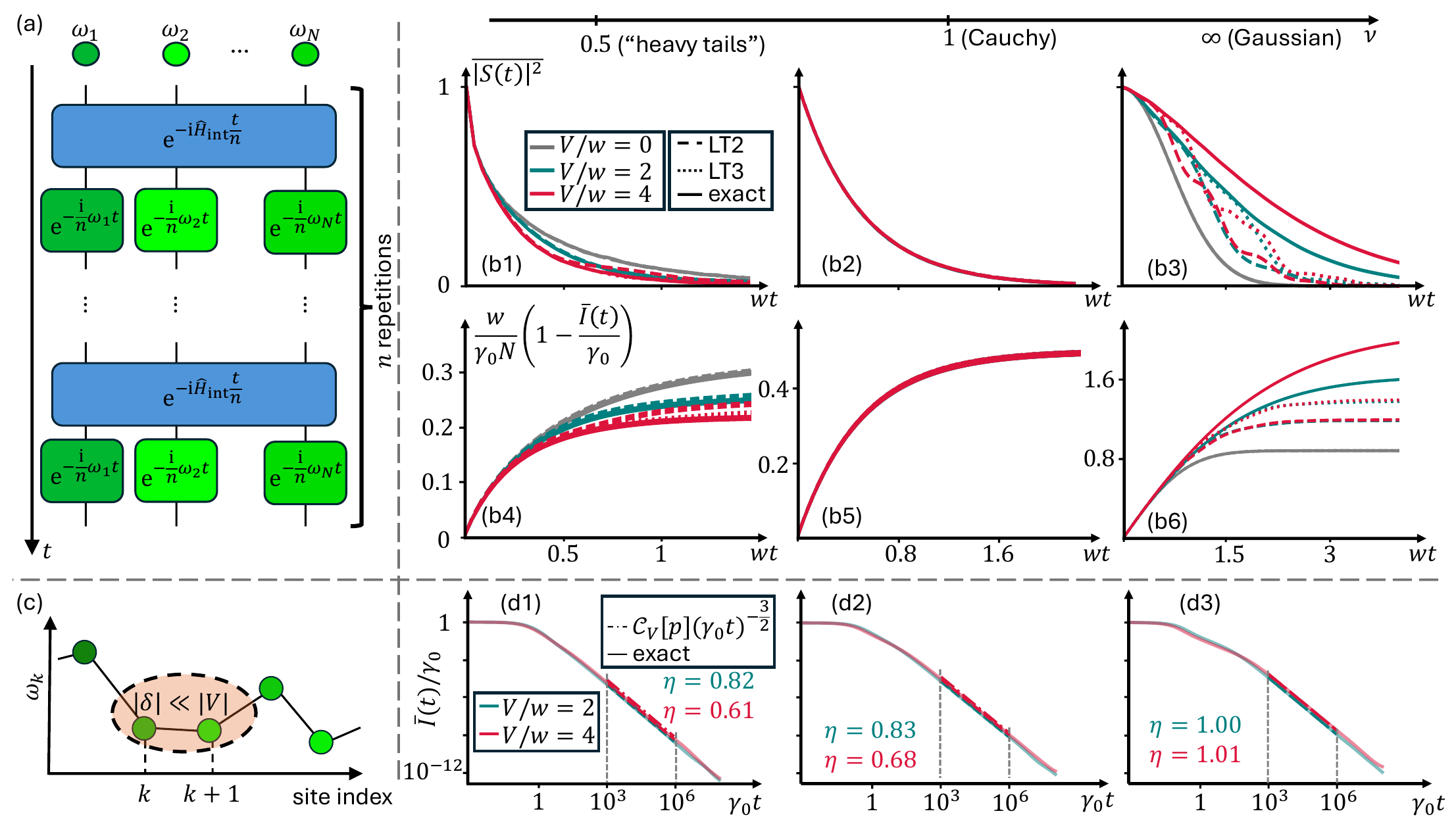}
    \caption{
        \textbf{Disorder-dependent bright-state survival and collective fluorescence: initial transient and later-time decay.}
        Results are shown for a periodic one-dimensional chain with Student's $t$ disorder, with columns corresponding to $\nu=0.5$ (tails heavier than Cauchy), $\nu=1$ (Cauchy), and $\nu\rightarrow\infty$ (Gaussian).
        (a) $n$-step Lie--Trotter decomposition alternating coupling and static on-site disorder, with independent detunings $\omega_k$ drawn from $p_\nu(\omega)$.
        (b1)--(b3) Disorder-averaged bright-state survival probability $\overline{|S(t)|^2}$ in the emission-free limit.
        (b4)–(b6) Initial-transient fluorescence from the maximally mixed single-excitation state $\hat\rho_0$, shown as the rescaled intensity drop $(w/N\gamma_0)\,[1-\bar I(t)/\gamma_0] \propto \int_0^t \overline{|S_{\rm eff}(\tau)|^2}\,d\tau$; larger values correspond to weaker emission. 
        LT curves use $\overline{|S_{\rm eff}|^2} \simeq |\bar S^{(n)}_{\rm eff;LT}|^2$.
        Solid, dashed, and dotted curves show exact numerical results, LT2, and LT3, respectively. Gray, teal, and crimson indicate $V/w=0$, $2$, and $4$.
        The coupling response reverses between heavier-than-Cauchy and Gaussian disorder; Cauchy curves overlap on the displayed scale.
        (c) Isolated pair of nearly resonant neighbors, $|\delta|=|\omega_k-\omega_{k+1}|\ll|V|$, surrounded by detuned emitters.
        (d1)--(d3) Later-time fluorescence for $V/w=2,4$: numerical results (solid) and the pair prediction $\bar I(t)/\gamma_0\simeq\mathcal C_V[p](\gamma_0 t)^{-3/2}$ (dash-dotted).
        Annotations give $\eta=\mathcal{C}_{\rm fit}/\mathcal{C}_V[p]$, with $\mathcal{C}_{\rm fit}$ fitted within the time windows bounded by the vertical dashed lines (see Supplemental Material).
        Parameters: $N=4096$; averages over $64$ disorder realizations. 
        Remaining parameters are given in Ref.~\cite{maison2026:collective_fluorescence_repo}.
    }
    \label{fig2:results}
\end{figure*}

To obtain analytical insight into the bright-state survival amplitude $S_{\mathrm{eff}}(t)$ (and through Eq.~\eqref{eq:intensity_as_integral}, the fluorescence intensity $I(t)$), we use a finite-$n$ Lie--Trotter approximation~\cite{trotter1959:on,suzuki1976:generalized} for the evolution operator:
\begin{equation} \label{eq:LT_approximation}
    e^{-i\hat H_{\mathrm{eff}}t}
    =
    \left(
        e^{-i\hat H_{\mathrm{dis}}\frac{t}{n}}
        e^{
            -i\left(
                \hat H_{\mathrm{int}}-i\hat\Gamma/2
            \right)\frac{t}{n}
        }
    \right)^n
    +
    O\left(\frac{t^2}{n}\right).
\end{equation}
Since $[\hat H_{\mathrm{int}},\hat\Gamma]\!=\!0$, we combine inter-emitter coupling and radiative decay in a single propagation step, alternating with the disorder-induced evolution.
The number of substeps $n$ controls the accuracy, with the exact evolution recovered as $n\!\to\!\infty$.
Small $n$ nevertheless yields explicit expressions that reveal how the disorder distribution shapes the coupling response.
Figure~\ref{fig2:results}(a) sketches the Lie--Trotter evolution, omitting $\hat{\Gamma}$ for simplicity.
Each step consists of evolution under $\hat{H}_{\mathrm{int}}$ for a time $t/n$,  followed by independent on-site phase accumulation $e^{-i\omega_k t/n}$ from $\hat{H}_{\mathrm{dis}}$. 
We denote the $n$-step Lie--Trotter approximations by LT$n$ (LT1, LT2, and so on).

We use the factorized evolution~\eqref{eq:LT_approximation} to calculate the bright-state survival amplitude averaged over independent on-site detunings drawn from $p_\nu(\omega)$.
The finite-$n$ results are denoted by $\bar{S}_{\mathrm{eff};\mathrm{LT}}^{(n)}(t)$.
For a one-dimensional periodic chain, the LT1 and LT2 approximations give
\begin{align} 
    \label{eq:Seff_LT1}
    \bar{S}_{\mathrm{eff};\mathrm{LT}}^{(1)}(t)
    &=
    \phi(t)\,a(t),
    \\
    \label{eq:Seff_LT2}
    \bar{S}_{\mathrm{eff};\mathrm{LT}}^{(2)}(t)
    &=
    a(t)\phi^2\!\left(\tfrac{t}{2}\right)\!
    +\!
    J_0(Vt)a\!\left(\tfrac{t}{2}\right)
    \left[
        \phi(t)\!-\!\phi^2\!\left(\tfrac{t}{2}\right)
    \right],
\end{align}
where $\phi(t)=\overline{e^{-i\omega t}}$ is the single-site characteristic function of the disorder, 
$a(t)\!=\!e^{-iE_0t-N\gamma_0t/2}$ describes disorder-free bright-state propagation, and $J_0$ is the zeroth-order Bessel function of the first kind.
These expressions are obtained in the thermodynamic limit $N\to\infty$ at fixed collective decay rate $N\gamma_0$.
The derivation, the $n=3$ result, and the results for higher dimensions are provided in the Supplemental Material.

\textit{Results.}
To understand the interplay of coupling and disorder, we start with the emission-free bright-state survival amplitude, $S(t)\!=\!S_{\mathrm{eff}}(t;\gamma_0\!=\!0)$.
Since $\ket{W}$ is an eigenstate of $\hat H_{\mathrm{int}}$, the coupling alone changes only the state phase.
Any decrease in $|S(t)|^2$ therefore reflects disorder-induced excitation transfer from the bright state.
In the LT1 approximation~\eqref{eq:Seff_LT1}, coupling $V$ enters only through a global phase.
The LT2 approximation (Eq.~\eqref{eq:Seff_LT2}) captures the coupling dependence of survival through the term containing the difference $\phi(t)\!-\!\phi^2(t/2)$.
At short times, it is negative for $\nu\!>\!1$ and positive for $\nu\!<\!1$.
Physically, $\phi^2(t/2)$ is the average phase factor of an excitation that spends half the time on each of two emitters, so it sees their mean detuning. 
Averaging narrows light-tailed detunings, but for tails heavier than Cauchy the mean is dominated by the rarer, strongly detuned emitter and is broader, so hopping speeds up dephasing.
For Cauchy disorder, $\nu\!=\!1$, the corresponding correction cancels, leaving coupling only in a global phase.
By Lloyd's theorem~\cite{lloyd1969:exactly, simon1983:equality}, this result is exact, $\bar S_{\rm eff}(t)=e^{-wt}a(t)$, for any $N$ and lattice dimension (see Supplemental Material).
Figure~\ref{fig2:results}(b1--b3) compares the initial-transient survival probability $\overline{|S(t)|^2}$ for $\nu\!=\!0.5$ (heavier-than-Cauchy), $\nu\!=\!1$ (Cauchy), and $\nu\!\to\!\infty$ (Gaussian).
Gray, teal, and crimson curves correspond to $V/w=0$, $2$, and $4$, respectively.
Solid curves show exact numerics, while dashed and dotted curves show LT2 and LT3 predictions, using $\overline{|S(t)|^2}\!\approx\!|\bar{S}(t)|^2$, neglecting the sample-to-sample variance, which is small during the initial transient for large $N$.
Code is available in Ref.~\cite{maison2026:collective_fluorescence_repo}.
The numerical results confirm the opposite coupling responses for heavier-than-Cauchy and Gaussian disorder, while the Cauchy curves overlap on the displayed scale.
Both approximations capture this reversal, with LT3 generally extending  quantitative agreement to longer times.
These trends are the time-domain counterparts of exchange narrowing and broadening in excitonic absorption~\cite{knapp1984:lineshapes, eisfeld2006:absorption, eisfeld2010:excitons}, whose lineshape is related to $\bar S(t)$ by Fourier transformation~\cite{heller1981:the, mukamel1995:principles}.
In turn, Fourier transforming the LT-based results for $\bar{S}(t)$ provides analytical approximations to the absorption lineshape (see Supplemental Material).

Including collective decay modifies the propagation factors but retains the characteristic-function combinations, so these trends persist for $S_{\rm eff}(t)$ and, through Eq.~\eqref{eq:intensity_as_integral}, translate into opposite fluorescence responses:
stronger coupling deepens the initial intensity drop for Gaussian disorder but weakens it for heavier-than-Cauchy disorder.
Figure~\ref{fig2:results}(b4–b6) shows this intensity drop, rescaled by $w / N\gamma_0$. 
Without rescaling, the drop is of order $N\gamma_0/w$ for $N\gamma_0\ll w$ and becomes of order unity when collective decay competes with disorder.
The numerical results retain the opposite coupling responses also beyond the time window in which the finite-$n$ LT approximations are accurate. 
After the initial drop, the averaged-amplitude approximation predicts an intensity plateau, since the integral in Eq.~\eqref{eq:intensity_as_integral} saturates once $|\bar S_{\rm eff}|^2$ has decayed.
Later, however, the neglected sample-to-sample variance contributes cumulatively through the time integral and becomes essential for describing the subsequent fluorescence decay, which we treat separately.

To describe the later-time post-transient fluorescence, we consider the eigenmodes $\ket{\alpha}$ of the Hermitian part of $\hat{H}_{\mathrm{eff}}$, with oscillator strengths $F_\alpha=N|\langle W|\alpha\rangle|^2$.
When radiative mixing between these modes is weak, their decay rates are $\gamma_0F_\alpha$ to leading order in $\gamma_0$.
For $\gamma_0t\gg1$, the remaining fluorescence is governed by weakly radiating modes with small $F_\alpha$.
In the Supplemental Material, we estimate their oscillator-strength statistics using an isolated-pair approximation, in which nearly resonant neighboring emitters support modes with small radiative strength.
For a one-dimensional chain, this yields the later-time fluorescence law
\begin{align} \label{eq:I_tail}
    \bar{I}(t)
    \simeq
    \gamma_0\mathcal{C}_V[p]\,(\gamma_0 t)^{-3/2},    
    \\
    \label{eq:C_amplitude}
    \mathcal{C}_V[p]
    =
    \sqrt{2\pi}\,|V|
    \int_{-\infty}^{+\infty}\mathrm{d}\omega\,p^2(\omega).
\end{align}
The pair approximation predicts a common $t^{-3/2}$ dependence, with an amplitude determined by the coupling and disorder.

Figure~\ref{fig2:results}(c) illustrates the isolated-pair picture: neighboring emitters with nearly equal detunings support an approximately antisymmetric mode with small oscillator strength, contributing to the slowly decaying fluorescence.
Figure~\ref{fig2:results}(d1)--(d3) compares numerical simulations (solid curves) with the analytical pair prediction (dash-dotted lines) for heavier-than-Cauchy, Cauchy, and Gaussian disorder, respectively.
We use $V/w\!=\!2$ and $4$ to match the initial-transient calculations, although these couplings lie beyond the controlled regime of the isolated-pair approximation.
We quantify amplitude agreement by fitting $\bar I(t)$ with a $(\gamma_0t)^{-3/2}$ law, allowing for a small exponent deviation and a subleading correction, over time windows that start after the initial transient and end before finite-size effects set in (see Supplemental Material), and define $\eta=\mathcal C_{\mathrm{fit}}/\mathcal C_V[p]$.
The pair approximation closely reproduces the Gaussian amplitudes but increasingly overestimates them for heavier tails and stronger coupling (see Supplemental Material).
Nevertheless, all displayed cases remain consistent with the $t^{-3/2}$ dependence over the investigated time windows, suggesting broader applicability of the predicted time scaling.
Comparisons at smaller $V/w$ and calculations in higher dimensions are provided in the Supplemental Material.

\textit{Conclusions.}
We have analyzed collective fluorescence from a maximally mixed single-excitation state of coupled emitters with on-site energy disorder.
During the initial transient, coupling suppresses emission for disorder with tails lighter than Cauchy and enhances it for heavier tails, analogous to motional narrowing and broadening~\cite{sagi2011:motional}; at the Cauchy boundary, the disorder-averaged bright-state survival amplitude is coupling-independent up to a phase.
At later times, the intensity follows a power-law $t^{-3/2}$ decay with an amplitude set by the density of nearly resonant neighbors. 
Rare, strongly detuned emitters thus control the initial transient, whereas common, nearly resonant neighbor pairs control the later-time tail.

Few-step Lie--Trotter factorization yields closed-form disorder averages of the survival amplitude. A Fourier transformation~\cite{heller1981:the, mukamel1995:principles} then also provides a closed-form expression of the absorption spectrum (see Supplemental Material) for an arbitrary distribution. 
These results complement the coherent-potential approximation~\cite{soven1967:coherent, taylor1967:vibrational, velicky1968:singleSite, elliott1974:theTheory}, which recovers Lloyd’s Green function for Cauchy disorder~\cite{lloyd1969:exactly, kumar1973:coherent}.
The isolated-pair approximation, analogous to the resonant-pair argument for localized systems~\cite{mott1979:electronic}, predicts a \(t^{-3/2}\) fluorescence tail, consistent with the \(t^{-1/2}\) population decay in ordered atomic chains \cite{henriet2019:critical}.
While the same exponent follows from Porter--Thomas statistics~\cite{porter1956:fluctuations}, the pair approximation also relates the tail amplitude to the coupling strength and the disorder distribution.

Both regimes are relevant to superfluorescence and its pulse shape, e.g., in perovskite nanocrystal superlattices~\cite{raino2018:superfluorescence, levy2024:collective}.
Linearized around the fully excited state, the polarization obeys the same single-excitation problem with the sign of the inter-emitter coupling reversed and collective gain in place of collective radiative decay.
Our initial-transient approach then governs the linear stage of the pulse build-up,
provided the burst occurs within the bright-state coherence time.
After the burst, the excitation left in the dark manifold is, to a first approximation, distributed as in our initial state and evolves under the same non-Hermitian Hamiltonian, so our later-time regime determines the shape of the post-burst tail.

These connections bear on two open questions of superfluorescence in solids.
The first is how the excitation-density threshold~\cite{biliroglu2022:room} depends on the disorder distribution and inter-emitter coupling, beyond the single width parameter usually assumed~\cite{mattiotti2020:thermal}.
The second is the nature of the slow emission component, commonly attributed to uncoupled emitters~\cite{raino2018:superfluorescence, katznelson2026:superfluorescent}.
Both can be tested by tuning the interparticle spacing~\cite{yu2026:cooperative} and the excitation density.
We leave the corresponding analysis, including the burst itself, where neither linearization applies, to future work.

\textit{Data availability.}
The code that supports the findings of this article is openly available~\cite{maison2026:collective_fluorescence_repo}.

\textit{Acknowledgments.}
This research was supported by Grant No.~2018288 from the United States-Israel Binational Science Foundation (BSF).

\bibliographystyle{apsrev}

\clearpage

\setcounter{equation}{0}
\renewcommand{\theequation}{S\arabic{equation}}

\setcounter{figure}{0}
\renewcommand{\thefigure}{S\arabic{figure}}

\setcounter{table}{0}
\renewcommand{\thetable}{S\arabic{table}}

\section{Supplemental Material}

\subsection{Fluorescence--survival relation}
\label{sm:fluorescence_survival}

In the Dicke limit, the collective jump operator takes any single-excitation state to the ground state.
The single-excitation block of the density matrix therefore evolves under the effective Hamiltonian~\eqref{eq:Heff} alone~\cite{lehmberg1970:radiaton, gross1982:superradiance},
\begin{equation}
    \hat\rho(t)=e^{-i\hat H_{\mathrm{eff}}t}\,\hat\rho_0\,e^{i\hat H_{\mathrm{eff}}^{\dagger}t},
    \label{eq:sm_rho_t}
\end{equation}
and its trace is the probability that no photon has been emitted by time $t$.
The emission rate is the rate at which this probability decreases:
\begin{equation}
    I(t)=-\frac{\partial}{\partial t}\mathrm{Tr}\,\hat\rho(t)
    =\mathrm{Tr}\!\left[\hat\Gamma\hat\rho(t)\right],
    \label{eq:sm_I_def}
\end{equation}
where we used $\hat H_{\mathrm{eff}}-\hat H_{\mathrm{eff}}^{\dagger}=-i\hat\Gamma$.

For the maximally mixed initial state $\hat\rho_0=\mathds{1}_N/N$ and collective decay operator $\hat\Gamma=N\gamma_0|W\rangle\langle W|$, Eqs.~\eqref{eq:sm_rho_t} and~\eqref{eq:sm_I_def} give
\begin{align} \label{seq:sm_I_norm}
    I(t)
    =
    \gamma_0\,\langle W|e^{-i\hat H_{\mathrm{eff}}t}&e^{i\hat H_{\mathrm{eff}}^{\dagger}t}|W\rangle
    =
    \gamma_0\,\langle\psi(t)|\psi(t)\rangle,
    \\
    |\psi(t)\rangle
    &\equiv 
    e^{i\hat H_{\mathrm{eff}}^{\dagger}t}|W\rangle\nonumber .
\end{align}
The norm of $|\psi(t)\rangle$ changes as
\begin{align} \label{seq:sm_norm_derivative}
    \frac{\partial}{\partial t}\langle\psi|\psi\rangle
    &=-i\langle\psi|\big(\hat H_{\mathrm{eff}}-\hat H_{\mathrm{eff}}^{\dagger}\big)|\psi\rangle
    =-\langle\psi|\hat\Gamma|\psi\rangle
    \nonumber
    \\
    &=
    -N\gamma_0\,\big|\langle W|\psi(t)\rangle\big|^2 .
\end{align}
The overlap is the complex conjugate of the bright-state survival amplitude,
$\langle W|\psi(t)\rangle=\langle W|e^{i\hat H_{\mathrm{eff}}^{\dagger}t}|W\rangle=S_{\mathrm{eff}}^{*}(t)$.
Hence
\begin{equation}
    \frac{\partial I}{\partial t}=-N\gamma_0^{2}\,|S_{\mathrm{eff}}(t)|^{2}.
\end{equation}
Integrating with the initial condition $I(0)=\gamma_0$ yields Eq.~\eqref{eq:intensity_as_integral} of the main text,
\begin{equation}
    I(t)=\gamma_0\left[1-N\gamma_0\int_0^t|S_{\mathrm{eff}}(\tau)|^{2}\,d\tau\right].
\end{equation}

The derivation uses only the Dicke form of $\hat\Gamma$ and the maximally mixed initial state.
It is therefore exact for every disorder realization, every $N$, and any coupling geometry.
Two consequences follow directly:
$I(t)$ decreases monotonically from $\gamma_0$, and the total emitted probability is
$\int_0^\infty I(t)\,dt=\mathrm{Tr}\,\hat\rho_0=1$ whenever no eigenmode of $\hat H_{\mathrm{eff}}$ is exactly dark.

\subsection{Lie--Trotter expressions for $S_{\mathrm{eff}}(t)$ in one, two, and three dimensions}
\label{sm:autocorrelation_LT}

In this section we derive the disorder-averaged Lie--Trotter approximations $\bar S^{(n)}_{\mathrm{eff};\mathrm{LT}}(t)$ of Eqs.~(\ref{eq:Seff_LT1}, \ref{eq:Seff_LT2}), obtain the next order, $n=3$, and generalize the results from the chain to square and cubic lattices with axis-dependent couplings.

We consider $N=L^d$ emitters on the sites of a $d$-dimensional hypercubic lattice with periodic boundary conditions: a chain ($d=1$), a square lattice ($d=2$), or a cubic lattice ($d=3$). 
We write $\ket{k}$ for the single-excitation state localized on emitter $k$. 
The effective Hamiltonian consists of three parts,
\begin{equation}\label{seq:Heff}
    \hat H_{\mathrm{eff}}
    =
    \hat H_{\mathrm{dis}} + \hat H_{\mathrm{int}} - \frac{i}{2}\hat\Gamma .
\end{equation}
The disorder term
\begin{equation}\label{seq:Hdis}
    \hat H_{\mathrm{dis}}
    =
    \sum_{k}\omega_{k}\ket{k}\bra{k}
\end{equation}
contains detunings $\omega_k$ drawn independently from a distribution $p(\omega)$. 
The coupling connects nearest neighbors, with a coupling constant $V_j$ along the lattice axis $j=1,\dots,d$:
\begin{equation}\label{seq:Hint}
    \hat H_{\mathrm{int}}
    =
    \sum_{j=1}^{d} V_j \sum_{\langle k,l\rangle_j}
    \Bigl(\ket{k}\bra{l}+\ket{l}\bra{k}\Bigr),
\end{equation}
where $\langle k,l\rangle_j$ runs over all pairs of nearest neighbors along axis $j$. 
Each emitter therefore has $2d$ neighbors, and the isotropic case of the main text corresponds to $V_j=V$.
The radiative decay $\hat{\Gamma}$ is treated in the fully collective (Dicke) limit, $\Gamma_{kl}=\gamma_0$ for all pairs of emitters. 
This approximation neglects the dependence of the dissipative coupling on the inter-emitter distance and applies to ensembles small compared with the emission wavelength. 
The decay operator is then proportional to the projector onto the
symmetric bright state $\ket{W}=N^{-1/2}\sum_k\ket{k}$,
\begin{equation}\label{seq:Gamma}
    \hat\Gamma
    =
    \gamma_0\sum_{k,l}\ket{k}\bra{l}
    =
    N\gamma_0\ket{W}\bra{W}.
\end{equation}
Since every emitter has exactly two neighbors along each axis, the bright state is also an eigenstate of the coupling, $\hat H_{\mathrm{int}}\ket{W}=E_0\ket{W}$ with $E_0=2\sum_j V_j$. 

For a single disorder realization, the $n$-step Lie--Trotter factorization~\eqref{eq:LT_approximation} approximates the bright-state survival amplitude by
\begin{align}\label{seq:S_LTn_realization}
    S^{(n)}_{\mathrm{eff};\mathrm{LT}}(t)
    &=
    \bra{W}\Bigl(
        e^{-i\hat H_{\mathrm{dis}}\tau}\,
        e^{-i(\hat H_{\mathrm{int}}-i\hat\Gamma/2)\tau}
    \Bigr)^{n}\ket{W},
    \\
    \tau&=\frac{t}{n}\nonumber,
\end{align}
which converges to $S_{\mathrm{eff}}(t)$ as $n\to\infty$.
To evaluate it, we first obtain the matrix elements of the two propagation steps in the site basis. 
We then carry out the site sums for a given realization and, finally, average over the detunings in the thermodynamic limit $N\to\infty$ at fixed $N\gamma_0$.

In the site basis, the disorder step is diagonal,
$\bigl(e^{-i\hat H_{\mathrm{dis}}\tau}\bigr)_{kl}=e^{-i\omega_k\tau}\delta_{kl}$.
To obtain the coupling--decay step, we note that $\hat\Gamma/2=\kappa\ket{W}\bra{W}$ with $\kappa=N\gamma_0/2$.
Since $\ket{W}\bra{W}$ is a projector, the exponential series collapses to
\begin{equation}
    e^{-\hat\Gamma\tau/2}
    =
    \mathds{1}
    -
    \bigl(1-e^{-\kappa\tau}\bigr)\ket{W}\bra{W}.
\end{equation}
Because $\hat H_{\mathrm{int}}$ and $\hat\Gamma$ commute, the coupling--decay step factorizes as $e^{-i\hat H_{\mathrm{int}}\tau}\,e^{-\hat\Gamma\tau/2}$.
Since $e^{-i\hat H_{\mathrm{int}}\tau}\ket{W}=e^{-iE_0\tau}\ket{W}$, this gives
\begin{align}
    e^{-i(\hat H_{\mathrm{int}}-i\hat\Gamma/2)\tau}
    &=
    e^{-i\hat H_{\mathrm{int}}\tau}
    -c(\tau)\ket{W}\bra{W},
    \\
    c(\tau)&=\bigl(1-e^{-\kappa\tau}\bigr)e^{-iE_0\tau}\nonumber.
\end{align}
With $\bigl(\ket{W}\bra{W}\bigr)_{kl}=1/N$, its matrix elements are
\begin{equation}\label{seq:U_def}
    U_{kl}(\tau)
    \equiv
    \Bigl(e^{-i(\hat H_{\mathrm{int}}-i\hat\Gamma/2)\tau}\Bigr)_{kl}
    =
    G_{kl}(\tau)-\frac{c(\tau)}{N},
\end{equation}
where $G_{kl}(\tau)=\bigl(e^{-i\hat H_{\mathrm{int}}\tau}\bigr)_{kl}$ is the matrix element of the disorder-free propagator. 
The correction is of order $1/N$ for each matrix element, but its sum over a row is of order one: it describes the decay of the bright state, while states orthogonal to $\ket{W}$ evolve under the coupling alone.

The disorder-free propagator follows from diagonalizing $\hat H_{\mathrm{int}}$ by a Fourier transformation. 
Let $r_{kj}\in\{0,\dots,L-1\}$ be the integer coordinate of emitter $k$ along axis $j$. 
Because of the periodic boundary conditions, the plane waves
\begin{align}\label{seq:plane_waves}
    \ket{q_1,\dots,q_d}
    &=
    \frac{1}{\sqrt N}\sum_k
    \exp\Bigl(i\sum_{j=1}^{d}q_j r_{kj}\Bigr)\ket{k},
    \\
    q_j&=\frac{2\pi s_j}{L},\quad s_j=0,\dots,L-1\nonumber,
\end{align}
form an eigenbasis of $\hat H_{\mathrm{int}}$, with energies
\begin{equation}\label{seq:band}
    \varepsilon(q_1,\dots,q_d)=2\sum_{j=1}^{d}V_j\cos q_j .
\end{equation}
The plane wave with all $q_j=0$ is the bright state $\ket{W}$, with energy $\varepsilon=E_0$. 
Expanding $e^{-i\hat H_{\mathrm{int}}\tau}$ in these eigenstates, and using that $\varepsilon$ is a sum of one-dimensional bands, the propagator factorizes over the axes:
\begin{equation}
\begin{split}
    G_{kl}(\tau)
    &=
    \frac{1}{N}\sum_{q_1,\dots,q_d}
    e^{-i\varepsilon(q_1,\dots,q_d)\tau}
    \prod_{j=1}^{d}e^{iq_j\rho_j}
    \\
    &=
    \prod_{j=1}^{d}
    \frac{1}{L}\sum_{q_j}e^{iq_j\rho_j}\,e^{-2iV_j\tau\cos q_j},
\end{split}
\end{equation}
where $\rho_j=r_{kj}-r_{lj}$ is the separation of the two emitters along axis $j$. 
In the thermodynamic limit, each sum over $q_j$ becomes an integral over the Brillouin zone. 
With the Jacobi--Anger expansion 
\begin{equation*}
    e^{-iz\cos q}=\sum_{m=-\infty}^{\infty}(-i)^m J_m(z)\,e^{imq},
\end{equation*}
each integral picks the single term $m=-\rho_j$, and $J_{-m}=(-1)^mJ_m$ gives
\begin{equation}\label{seq:G_bessel}
    G_{kl}(\tau)
    =
    \prod_{j=1}^{d}(-i)^{|\rho_j|}J_{|\rho_j|}(2V_j\tau).
\end{equation}
For finite $L$, Eq.~\eqref{seq:G_bessel} holds as long as the excitation does not wrap around the lattice, $2|V_j|\tau\ll L$, with $\rho_j$ taken as the shorter of the two distances around the ring.
In particular, the return amplitude is the same for all sites,
\begin{equation}\label{seq:G0_bessel}
    G_0(\tau)\equiv G_{kk}(\tau)=\prod_{j=1}^{d}J_0(2V_j\tau).
\end{equation}

We start with $n=1$, for which Eq.~\eqref{seq:S_LTn_realization} gives
\begin{equation}\label{seq:S_LT1_chain}
\begin{split}
    S^{(1)}_{\mathrm{eff};\mathrm{LT}}(t)
    &=
    \bra{W}
        e^{-i\hat H_{\mathrm{dis}}t}\,
        e^{-i(\hat H_{\mathrm{int}}-i\hat\Gamma/2)t}
    \ket{W}
    \\
    &=
    a(t)\bra{W}e^{-i\hat H_{\mathrm{dis}}t}\ket{W}
    \\
    &=
    \frac{a(t)}{N}\sum_{k}e^{-i\omega_k t}.
\end{split}
\end{equation}
Since $e^{-i\hat H_{\mathrm{int}}t}\ket{W}=e^{-iE_0t}\ket{W}$, the coupling--decay step multiplies the bright state by $a(t)=e^{-iE_0t}-c(t)=e^{-iE_0t-\kappa t}$, and the remaining disorder step is diagonal in the site basis.
To average over the detunings, we introduce the characteristic function of the distribution $p(\omega)$,
\begin{equation}\label{seq:phi_def}
    \phi(t)
    =
    \overline{e^{-i\omega t}}
    =
    \int_{-\infty}^{+\infty}d\omega\,p(\omega)\,e^{-i\omega t}.
\end{equation}
Averaging Eq.~\eqref{seq:S_LT1_chain}, we obtain for $n=1$
\begin{equation}\label{seq:S_LT1_averaged}
    \bar S^{(1)}_{\mathrm{eff};\mathrm{LT}}(t)
    =
    a(t)\,\phi(t),
\end{equation}
which is Eq.~\eqref{eq:Seff_LT1} of the main text. 
At this order, the coupling enters only through the phase and decay of the bright state, $a(t)=e^{-iE_0t-\kappa t}$, and the disorder only through $\phi(t)$.
The interplay between coupling and disorder first appears at $n=2$.

We now consider $n=2$. Before averaging over the disorder, we have
\begin{widetext}
\begin{equation}\label{seq:S_LT2_chain}
\begin{split}
    S^{(2)}_{\mathrm{eff};\mathrm{LT}}(t)
    &=
    \bra{W}
        \Bigl(
            e^{-i\hat H_{\mathrm{dis}}t/2}\,
            e^{-i(\hat H_{\mathrm{int}}-i\hat\Gamma/2)t/2}
        \Bigr)^2
    \ket{W}
    \\
    &=
    a\!\left(\tfrac{t}{2}\right)
    \bra{W}
        e^{-i\hat H_{\mathrm{dis}}t/2}\,
        e^{-i(\hat H_{\mathrm{int}}-i\hat\Gamma/2)t/2}\,
        e^{-i\hat H_{\mathrm{dis}}t/2}
    \ket{W}
    =
    \frac{a\!\left(t/2\right)}{N}\sum_{k,l}
    e^{-i\omega_k t/2}\,U_{kl}\!\left(\tfrac{t}{2}\right)\,e^{-i\omega_l t/2}
    \\
    &=
    \frac{a\!\left(t/2\right)}{N}
    \sum_{k,l}
    e^{-i(\omega_k+\omega_l)t/2}\,G_{kl}\!\left(\tfrac{t}{2}\right)
    -
    \frac{a\!\left(t/2\right)c\!\left(t/2\right)}{N^2}
    \sum_{k,l}e^{-i(\omega_k+\omega_l)t/2}.
\end{split}
\end{equation}
\end{widetext}
In the second line, the rightmost coupling--decay step acts on the bright state and only multiplies it by $a(t/2)$, and we then expand the remaining product in the site basis, using $\bra{W}\cdot\ket{W}=N^{-1}\sum_{k,l}\bra{k}\cdot\ket{l}$ and the diagonal form of the disorder steps.
In the last line, we substituted Eq.~\eqref{seq:U_def}. Equation~\eqref{seq:S_LT2_chain} is exact within LT2 for a single disorder realization; the detunings enter only through the
phase factors $e^{-i(\omega_k+\omega_l)t/2}$.

Now we perform the average over the detunings. 
Since they are independent, the average of the phase factor depends only on whether the two sites coincide. 
For $k\neq l$ it factorizes into $\phi^2(t/2)$, while for $k=l$ it equals $\overline{e^{-i\omega_k t}}=\phi(t)$. 
Both cases are combined in
\begin{equation}\label{seq:phase_avg2}
    \overline{e^{-i(\omega_k+\omega_l)t/2}}
    =
    \phi^2\!\left(\tfrac{t}{2}\right)
    +\left[\phi(t)-\phi^2\!\left(\tfrac{t}{2}\right)\right]\delta_{kl}.
\end{equation}
In the first sum of Eq.~\eqref{seq:S_LT2_chain}, the constant part $\phi^2(t/2)$ multiplies the sum of all propagator matrix elements, 
which equals $N^{-1}\sum_{k,l}G_{kl}(t/2)=e^{-iE_0t/2}$, since $\sum_l G_{kl}(\tau) = \sqrt N\bra{k}e^{-i\hat H_{\mathrm{int}}\tau}\ket{W} =e^{-iE_0\tau}$.
The Kronecker delta selects the return amplitude $G_{kk}(t/2)=G_0(t/2)$. 
In the second sum, the delta contributes only $N$ of the $N^2$ terms and vanishes in the thermodynamic limit. 
The disorder-averaged amplitude is therefore
\begin{equation}
\begin{split}
    \bar S^{(2)}_{\mathrm{eff};\mathrm{LT}}(t)
    &=
    a\!\left(\tfrac{t}{2}\right)\Bigl\{
        \phi^2\!\left(\tfrac{t}{2}\right)
        \left[e^{-iE_0t/2}-c\!\left(\tfrac{t}{2}\right)\right]
        \\
        &\ +\left[\phi(t)-\phi^2\!\left(\tfrac{t}{2}\right)\right]
        G_0\!\left(\tfrac{t}{2}\right)
    \Bigr\}
    \\
    &=
    a(t)\,\phi^2\!\left(\tfrac{t}{2}\right)
    +a\!\left(\tfrac{t}{2}\right)G_0\!\left(\tfrac{t}{2}\right)
    \left[\phi(t)-\phi^2\!\left(\tfrac{t}{2}\right)\right],
\end{split}
\end{equation}
where we used $e^{-iE_0t/2}-c(t/2)=a(t/2)$ and $a^2(t/2)=a(t)$.
With $G_0(t/2)=\prod_jJ_0(V_jt)$ from Eq.~\eqref{seq:G0_bessel}, we finally obtain
\begin{equation}\label{seq:S_LT2_averaged}
    \bar S^{(2)}_{\mathrm{eff};\mathrm{LT}}(t)
    =
    a(t)\,\phi^2\!\left(\tfrac{t}{2}\right)
    +a\!\left(\tfrac{t}{2}\right)
    \prod_{j=1}^{d}J_0(V_jt)
    \left[\phi(t)-\phi^2\!\left(\tfrac{t}{2}\right)\right],
\end{equation}
which reduces to Eqs.~(\ref{eq:Seff_LT1}, \ref{eq:Seff_LT2}) of the main text for the isotropic chain, $d=1$ and $V_1=V$.

In the same manner, we obtain the three-step approximation $S^{(3)}_{\mathrm{eff};\mathrm{LT}}(t)$. 
Before averaging, it reads
\begin{widetext}
\begin{equation}\label{seq:S_LT3_chain}
\begin{split}
    S^{(3)}_{\mathrm{eff};\mathrm{LT}}(t)
    &=
    \bra{W}
        \Bigl(
            e^{-i\hat H_{\mathrm{dis}}t/3}\,
            e^{-i(\hat H_{\mathrm{int}}-i\hat\Gamma/2)t/3}
        \Bigr)^3
    \ket{W}
    \\
    &=
    a\!\left(\tfrac{t}{3}\right)
    \bra{W}
        e^{-i\hat H_{\mathrm{dis}}t/3}\,
        e^{-i(\hat H_{\mathrm{int}}-i\hat\Gamma/2)t/3}\,
        e^{-i\hat H_{\mathrm{dis}}t/3}\,
        e^{-i(\hat H_{\mathrm{int}}-i\hat\Gamma/2)t/3}\,
        e^{-i\hat H_{\mathrm{dis}}t/3}
    \ket{W}
    \\
    &=
    \frac{1}{N}\,a\!\left(\tfrac{t}{3}\right)\sum_{k,x,y}
    e^{-i\omega_k t/3}\,U_{kx}\!\left(\tfrac{t}{3}\right)\,
    e^{-i\omega_x t/3}\,U_{xy}\!\left(\tfrac{t}{3}\right)\,
    e^{-i\omega_y t/3}
    \\
    &=
    \frac{1}{N}\,a\!\left(\tfrac{t}{3}\right)\sum_{k,x,y}
    e^{-i(\omega_k+\omega_x+\omega_y)t/3}
    \Bigl[
        G_{kx}G_{xy}
        -\frac{c}{N}\bigl(G_{kx}+G_{xy}\bigr)
        +\frac{c^2}{N^2}
    \Bigr],
\end{split}
\end{equation}
\end{widetext}
where in the last line all propagators and $c$ are evaluated at $t/3$.
As for $n=2$, the rightmost coupling--decay step acts on the bright state and gives the factor $a(t/3)$. 
We then expand the remaining product in the site basis: $k$, $x$, and $y$ label the sites occupied by the excitation during the three disorder steps. 
Finally, we substitute Eq.~\eqref{seq:U_def} for the two remaining coupling--decay steps. 
In the brackets, the first term describes two coherent hops; the second, one collective-decay step combined with one hop; and the third, two collective-decay steps.
Equation~\eqref{seq:S_LT3_chain} is exact within LT3 for a single disorder realization; the detunings again enter only through the phase factors.

To average Eq.~\eqref{seq:S_LT3_chain} over the detunings, we again note that the average of the phase factor depends only on which of the sites $k$, $x$, $y$ coincide. 
It equals $\phi^3(t/3)$ for three distinct sites, $\phi(2t/3)\,\phi(t/3)$ when exactly two of them coincide, and $\phi(t)$ when all three coincide. 
These cases are combined in
\begin{equation}\label{seq:phase_avg3}
\begin{split}
    \overline{e^{-i(\omega_k+\omega_x+\omega_y)t/3}}
    ={}&
    \phi^3\!\left(\tfrac{t}{3}\right)
    +\mu_2(t)\bigl(\delta_{kx}+\delta_{xy}+\delta_{ky}\bigr)
    \\
    &+\mu_3(t)\,\delta_{kx}\delta_{xy},
\end{split}
\end{equation}
with
\begin{equation}\label{seq:mu}
\begin{split}
    \mu_2(t)&=\phi\!\left(\tfrac{2t}{3}\right)\phi\!\left(\tfrac{t}{3}\right)
    -\phi^3\!\left(\tfrac{t}{3}\right),
    \\
    \mu_3(t)&=\phi(t)
    -3\,\phi\!\left(\tfrac{2t}{3}\right)\phi\!\left(\tfrac{t}{3}\right)
    +2\,\phi^3\!\left(\tfrac{t}{3}\right).
\end{split}
\end{equation}
We substitute Eq.~\eqref{seq:phase_avg3} into the first term of Eq.~\eqref{seq:S_LT3_chain}. 
The constant part $\phi^3(t/3)$ multiplies $N^{-1}\sum_{k,x,y}G_{kx}G_{xy}=e^{-2iE_0t/3}$, obtained by applying the row sum twice. 
Each Kronecker delta reduces the triple sum to a lattice sum of propagators: 
(\textit{i}) for $k=x$ and for $x=y$, a return amplitude times a row sum gives $G_0(t/3)\,e^{-iE_0t/3}$;
(\textit{ii}) for $k=y$, the sum over $x$ is a matrix product, $N^{-1}\sum_{k,x}G_{kx}(t/3)\,G_{xk}(t/3) = N^{-1}\sum_k\bigl(e^{-2i\hat H_{\mathrm{int}}t/3}\bigr)_{kk}=G_0(2t/3)$;
(\textit{iii}) for $k=x=y$, the result is $G_0^2(t/3)$.
In the second term of Eq.~\eqref{seq:S_LT3_chain}, one of the three sites does not enter the propagator and is summed freely. Coincidences involving it are therefore suppressed by $1/N$, and each of the two contributions gives $\phi^3(t/3)\,e^{-iE_0t/3}+\mu_2(t)\,G_0(t/3)$. 
The third term gives
$c^2(t/3)\,\phi^3(t/3)$. 
Collecting all terms, we obtain
\begin{widetext}
\begin{equation}
    \bar S^{(3)}_{\mathrm{eff};\mathrm{LT}}(t)
    =
    a\!\left(\tfrac{t}{3}\right)\Bigl\{
        \phi^3\!\left(\tfrac{t}{3}\right)
        \Bigl[e^{-iE_0t/3}-c\!\left(\tfrac{t}{3}\right)\Bigr]^2
        +\mu_2(t)\Bigl[
            2\Bigl(e^{-iE_0t/3}-c\!\left(\tfrac{t}{3}\right)\Bigr)
            G_0\!\left(\tfrac{t}{3}\right)
            +G_0\!\left(\tfrac{2t}{3}\right)
        \Bigr]
        +\mu_3(t)\,G_0^2\!\left(\tfrac{t}{3}\right)
    \Bigr\}.
\end{equation}
\end{widetext}
With $e^{-iE_0t/3}-c(t/3)=a(t/3)$ and $a^m(t/3)=a(mt/3)$, this becomes
\begin{equation}\label{seq:S_LT3_averaged}
\begin{split}
    \bar S^{(3)}_{\mathrm{eff};\mathrm{LT}}(t)
    ={}&
    a(t)\,\phi^3\!\left(\tfrac{t}{3}\right)
    \\
    &+
    \mu_2(t)
    \Bigl[
        2a\!\left(\tfrac{2t}{3}\right)G_0\!\left(\tfrac{t}{3}\right)
        +a\!\left(\tfrac{t}{3}\right)G_0\!\left(\tfrac{2t}{3}\right)
    \Bigr]
    \\
    &+a\!\left(\tfrac{t}{3}\right)
    \mu_3(t)\,
    G_0^2\!\left(\tfrac{t}{3}\right),
\end{split}
\end{equation}
where $G_0(t/3)=\prod_jJ_0(2V_jt/3)$ and $G_0(2t/3)=\prod_jJ_0(4V_jt/3)$.

\begin{figure*}
    \centering
    \includegraphics[width=\linewidth]{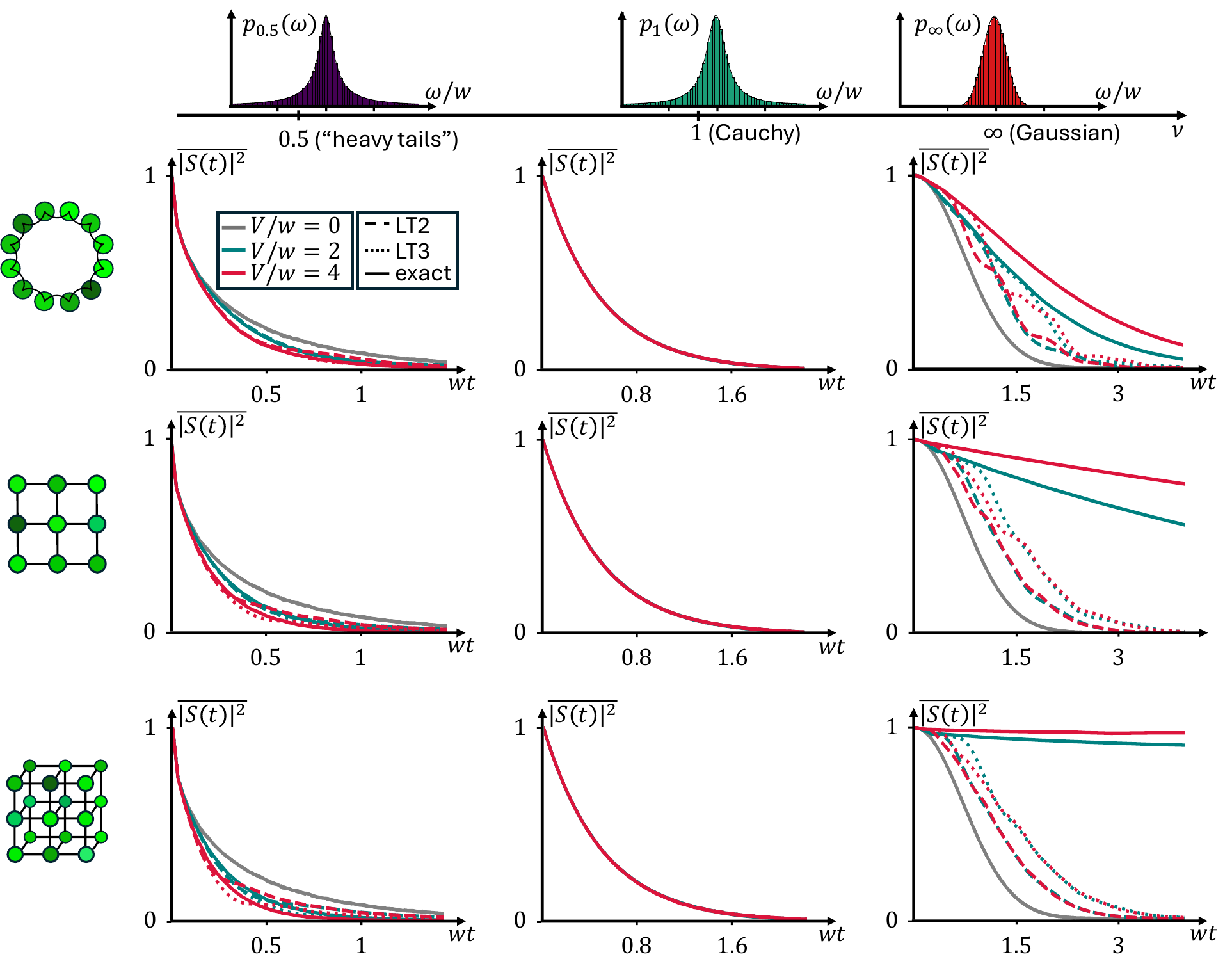}
    \caption{\textbf{Bright-state survival in one, two, and three dimensions: exact numerics and Lie--Trotter approximations.}
    Disorder-averaged survival probability $\overline{|S(t)|^2}$ of the bright state $\ket{W}$ in the emission-free limit, $\gamma_0=0$, for the periodic chain (top row), square lattice (middle row), and cubic lattice (bottom row), with isotropic nearest-neighbor coupling $V$. 
    Columns correspond to Student's $t$ disorder with $\nu=0.5$ (tails heavier than Cauchy), $\nu=1$
    (Cauchy), and $\nu\to\infty$ (Gaussian); the histograms at the top show the sampled on-site detunings. 
    Gray, teal, and crimson indicate $V/w=0$, $2$, and $4$. 
    Solid curves show exact numerical results; dashed and dotted curves show the LT2 and LT3 approximations, Eqs.~\eqref{seq:S_LT2_averaged} and \eqref{seq:S_LT3_averaged}, plotted as $|\bar{S}_{\mathrm{eff};\mathrm{LT}}^{(n)}(t)|^2$ at $\gamma_0=0$. 
    For Cauchy disorder, all curves coincide, on the scale of the figure, with $|\bar S(t)|^2=e^{-2wt}$ from Lloyd's exact result. 
    For Gaussian disorder in two and three dimensions, the exact survival is strongly enhanced by the coupling, whereas the LT curves approach the $V$-independent limit $|\phi(t/n)|^{2n}$ (see text). 
    The top row corresponds to Fig.~\ref{fig2:results}(b1)--(b3) of the main text. 
    Parameters: $N=4096$ ($L=4096$, $64$, and $16$ for $d=1,2,3$), averaged over $64$ realizations; the remaining parameters are given in Ref.~\cite{maison2026:collective_fluorescence_repo}.
    }
    \label{sm:fig:coherence}
\end{figure*}

To test these approximations, we compare them with exact numerical results.
Figure~\ref{sm:fig:coherence} shows the disorder-averaged bright-state survival probability in the emission-free limit, $\overline{|S(t)|^2}$ with
$S(t)=S_{\mathrm{eff}}(t;\gamma_0=0)$, obtained numerically and within the LT2 and LT3 approximations in one, two, and three dimensions. 
The detunings follow the Student's $t$ distribution~\eqref{eq:student_distribution}, with the width $w$ and the tail index $\nu$ treated as independent parameters. 
We show $V/w=0$, $2$, and $4$ for $\nu=0.5$ (tails heavier than Cauchy), $\nu=1$ (Cauchy), and $\nu\to\infty$ (Gaussian). 
The numerical parameters are given in
Ref.~\cite{maison2026:collective_fluorescence_repo}.

The response of the survival probability to the coupling depends
qualitatively on the disorder distribution. 
For $\nu=0.5$, stronger coupling accelerates the decay of $\overline{|S(t)|^2}$, the time-domain counterpart of exchange broadening. 
For Gaussian disorder, stronger coupling slows the decay, the counterpart of exchange narrowing. 
For Cauchy disorder, the survival probability does not depend on the coupling, in agreement with Lloyd's exact result (see next section).
The LT2 result~\eqref{seq:S_LT2_averaged} makes the origin of this reversal explicit. 
At $\gamma_0=0$, the coupling enters $|\bar S^{(2)}_{\mathrm{eff};\mathrm{LT}}|^2$, to first order in the correction, through the factor $\prod_jJ_0(V_jt)\cos\bigl(\sum_jV_jt\bigr)$, which decreases from unity at short times as the coupling grows. 
This factor multiplies $\phi(t)-\phi^2(t/2)$, whose sign at short times is set by the tails. 
For $\nu<2$, $\phi(t)\simeq1-c\,|wt|^{\nu}$, and the difference is proportional to $2^{1-\nu}-1$: positive for $\nu<1$, zero for $\nu=1$, and negative for $1<\nu<2$. 
For $\nu>2$, the leading term is quadratic in $t$, and the difference is again negative.

Both approximations reproduce the direction of the coupling response in all three geometries, and for Cauchy disorder every LT order is exact, since all correction terms vanish. 
In one dimension, LT3 agrees with the exact results over a longer time window than LT2, consistent with the validity condition $Vt/n\lesssim1$ for each Trotter step, and the agreement is better for heavy-tailed disorder, where the survival probability decays within this window. 
For Gaussian disorder in two and three dimensions, by contrast, the LT approximations fail quantitatively. At strong coupling, the Bessel factors vanish and $\bar S^{(n)}_{\mathrm{eff};\mathrm{LT}}(t)\to a(t)\phi^n(t/n)$, independent of $V$: an $n$-step approximation can describe narrowing at most by averaging over $n$ sites. 
This limit is reached sooner in higher dimensions, where the return amplitude $G_0$ decays faster. 
It explains why the LT2 and LT3 curves for $V/w=2$ and $4$ nearly coincide there and decay much faster than the exact results, which show strong exchange narrowing.

From the amplitudes $\bar S_{\mathrm{eff}}(t)$ with $\gamma_0\neq0$, we compute the emission intensity with Eq.~\eqref{eq:intensity_as_integral}. 
In the LT curves, we replace $\overline{|S_{\mathrm{eff}}|^2}$ by $|\bar S_{\mathrm{eff}}|^2$, neglecting the sample-to-sample variance of $S_{\mathrm{eff}}$. 
This variance is of order $1/N$ at any given time. 
In Eq.~\eqref{eq:intensity_as_integral}, however, it is multiplied by $N\gamma_0$ and integrated over time, so its contribution grows as $\gamma_0 t$. 
It is therefore negligible during the initial transient, $\gamma_0t\ll1$, but is important in the later-time regime.

\begin{figure*}
    \centering
    \includegraphics[width=\linewidth]{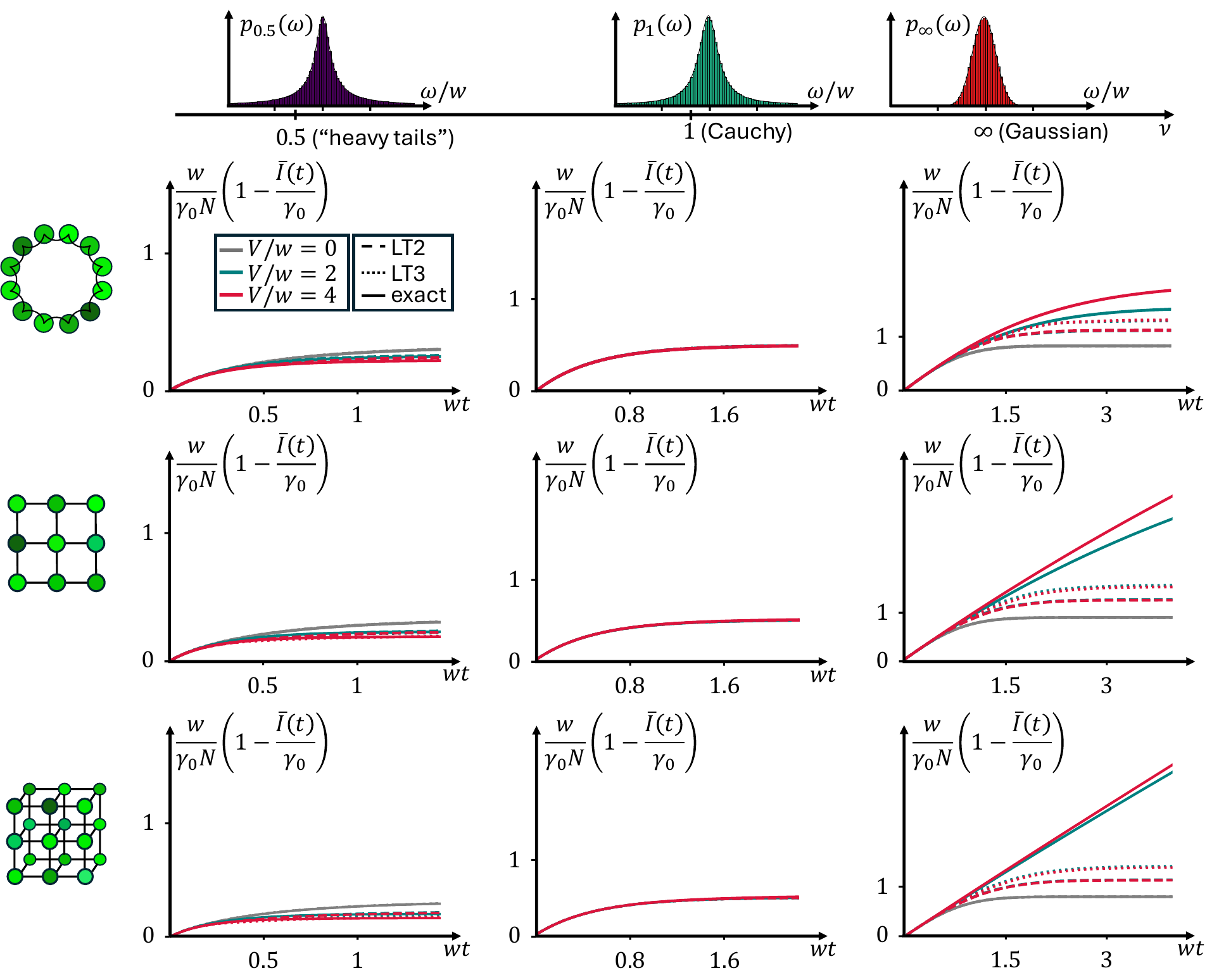}
    \caption{\textbf{Initial-transient fluorescence in one, two, and three dimensions: exact numerics and Lie--Trotter approximations.}
    Rescaled intensity drop $(w/N\gamma_0)\bigl[1-\bar I(t)/\gamma_0\bigr]$ for the maximally mixed single-excitation initial state, for the periodic chain (top row), square lattice (middle row), and cubic lattice (bottom row), with isotropic nearest-neighbor coupling $V$; larger values correspond to weaker emission. 
    Columns correspond to Student's $t$ disorder with $\nu=0.5$ (tails heavier than Cauchy), $\nu=1$ (Cauchy), and $\nu\to\infty$ (Gaussian); the histograms at the top show the sampled on-site detunings. 
    Gray, teal, and crimson indicate $V/w=0$, $2$, and $4$. 
    Solid curves show exact numerical results; dashed and dotted curves show the LT2 and LT3 approximations, obtained from Eq.~\eqref{eq:intensity_as_integral} with $\overline{|S_{\mathrm{eff}}|^2}$ replaced by $|\bar S^{(n)}_{\mathrm{eff};\mathrm{LT}}|^2$ [Eqs.~\eqref{seq:S_LT2_averaged} and \eqref{seq:S_LT3_averaged}].
    For Cauchy disorder, all curves approach the coupling-independent plateau $w/(2w+N\gamma_0)\simeq1/2$. 
    For Gaussian disorder without coupling, the plateau is $\sqrt{\pi}/2$; at strong coupling, the LT$n$ curves approach $\sqrt{n\pi}/2$, whereas in two and three dimensions the exact drop keeps growing nearly linearly, $\simeq wt$, since the bright state barely decays within the displayed window (see text). 
    The top row corresponds to Fig.~\ref{fig2:results}(b4)--(b6) of the main text.
    Parameters: $N=4096$ ($L=4096$, $64$, and $16$ for $d=1,2,3$), $N\gamma_0/w\approx8\times10^{-3}$, averaged over $64$ realizations; the remaining parameters are given in Ref.~\cite{maison2026:collective_fluorescence_repo}.}
    \label{sm:fig:intensity}
\end{figure*}

Figure~\ref{sm:fig:intensity} shows the rescaled intensity drop
$(w/N\gamma_0)\bigl[1-\bar I(t)/\gamma_0\bigr]$. 
It displays the same interplay between the disorder distribution and the coupling: stronger coupling increases the drop for Gaussian disorder, reduces it for $\nu=0.5$, and leaves it unchanged for Cauchy disorder. 
Within the averaged-amplitude approximation, the rescaled drop saturates at $w\int_0^\infty|\bar S_{\mathrm{eff}}(\tau)|^2\,d\tau$ once the bright-state amplitude has decayed, so the plateau height measures the effective bright-state lifetime in units of $1/w$. 
For Gaussian disorder in two and three dimensions, however, the bright state barely decays within the displayed window, and the exact drop grows nearly linearly, $\simeq wt$, whereas the LT curves saturate at the $V$-independent values $\sqrt{n\pi}/2$.

\subsection{Exact Cauchy result from the Lloyd theorem} \label{sm:cacuhy_case_lloyd}

Here we prove  that $V$-independence of $\bar{S}_{\mathrm{eff}}(t)$ in the Cauchy disorder case is not a finite-$n$ artifact of LT1, LT2 and LT3 (Eqs. \eqref{seq:S_LT1_averaged}, \eqref{seq:S_LT2_averaged}, \eqref{seq:S_LT3_averaged}), but an exact result for the Cauchy distribution of the disorder.
For this, we introduce the bright-state projected Green function corresponding to the Hamiltonian $\hat{H}_{\mathrm{eff}}$ for given disorder realization:
\begin{equation} \label{seq:green_function}
    G_{W}(z) 
    = 
    \bra{W} \left(z - \hat{H}_{\mathrm{eff}}\right)^{-1} \ket{W}.
\end{equation}
For a given realization, $G_W(z)$ depends on $\omega_1,\dots,\omega_N$ only through the diagonal part of $\hat H_{\mathrm{eff}}$.

For $\operatorname{Im}z>0$, the bright-state-projected Green function $G_W(z)$ and the bright-state survival amplitude $S_{\mathrm{eff}}(t)$ are related through the Fourier transformation:
\begin{subequations} \label{seq:laplace}
    \begin{equation} \label{seq:laplace_direct}
        G_{W}(z)
        =
        -i\int\limits_{0}^{\infty}\mathrm{d}t\, e^{izt}\, S_{\mathrm{eff}}(t),
    \end{equation}
    \begin{equation} \label{seq:laplace_inverse}
        S_{\mathrm{eff}}(t)
        =
        \frac{i}{2\pi}\int\limits_{-\infty}^{\infty}\mathrm{d}\omega\, e^{-i\omega t}\, G_{W}(\omega + i0).
    \end{equation}
\end{subequations}

Consequently, the survival amplitude averaged over the disorder, $\bar{S}_{\mathrm{eff}}(t)$, is obtained from the disorder-averaged Green function
\begin{equation} \label{seq:average_green_function}
    \bar{G}_{W}(z) 
    = 
    \int\mathrm{d}\omega_1\dots\mathrm{d}\omega_N\, p(\omega_1)\dots p(\omega_N)\,
    G_W(z)
\end{equation}
by the inverse transform in Eq.~\eqref{seq:laplace_inverse}.
Here, $p(\omega)$ is the distribution for one-emitter transition frequency detuning.

We take the on-site energy detunings $\omega_j$ to be independent Cauchy variables with half-width $w$,
\begin{equation} \label{seq:cauchy_pdf}
    p_{\mathrm{C}}(\omega)
    =
    \frac{1}{\pi}
    \frac{w}{\omega^{2}+w^{2}}.
\end{equation}
This is the $\nu=1$ member of the Student's $t$ family~\eqref{eq:student_distribution}.

To obtain a closed expression for $\bar{G}_{W}(z)$ for the Cauchy distribution, we use the Lloyd technique~\cite{lloyd1969:exactly, simon1983:equality}.
For $\operatorname{Im}z>0$, $G_{W}(z)$ is an analytic and bounded function of each on-site energy $\omega_j$ in the lower half-plane $\operatorname{Im}\omega_j\le 0$.
This property, established in Refs.~\cite{lloyd1969:exactly, simon1983:equality} for Hermitian Hamiltonians, holds here as well, because the dissipative term $-\tfrac{i}{2}\hat{\Gamma}$ with $\hat{\Gamma}\ge 0$ shifts all singularities further into the upper half-plane of $\omega_j$.
The average over $\omega_j$ can therefore be evaluated by closing the integration contour in the lower half-plane, where the only singularity is the pole of $p_{\mathrm{C}}(\omega_j)$ at $\omega_j=-iw$.
As a result, the average over different detuning realizations reduces to the substitution $\omega_j\to -iw$.
The substitution preserves the analyticity in the remaining on-site energies, so the procedure can be repeated site by site.
Averaging over all $N$ sites yields Lloyd's result,
\begin{equation}
    \overline{\bigl(z-\hat{H}_{\mathrm{eff}}\bigr)^{-1}}
    =
    \bigl(z+iw-\hat{H}_{\mathrm{int}}+\tfrac{i}{2}\hat{\Gamma}\bigr)^{-1}.
\label{eq:lloyd}
\end{equation}
The disorder enters only as a uniform imaginary shift $-iw\,\mathds{1}$, which commutes with both $\hat{H}_{\mathrm{int}}$ and $\hat{\Gamma}$.

We project the averaged resolvent in Eq.~\eqref{eq:lloyd} onto $\ket{W}$.
This is straightforward, because $\ket{W}$ is a simultaneous eigenstate of $\hat{H}_{\mathrm{int}}$ and $\hat{\Gamma}$, with eigenvalues $E_0$ and $\gamma_0 N$, respectively.
We obtain a single pole,
\begin{equation}
    \bar{G}_{W}(z)
    =
    \frac{1}{z-E_0+i(w+\kappa)},
    \qquad
    \kappa=\frac{\gamma_0 N}{2}.
\label{eq:GW_cauchy}
\end{equation}
The transform~\eqref{seq:laplace_inverse} then gives the exact disorder-averaged survival amplitude and probability:
\begin{subequations} \label{seq:cauchy_exact}
    \begin{equation}
        \bar{S}_{\mathrm{eff}}(t)
        =
        e^{-iE_0t}\,e^{-(w+\kappa)t},    
    \end{equation}
    \begin{equation}
        \left|\bar{S}_{\mathrm{eff}}(t)\right|^2
        =
        e^{-(2w+\gamma_0N)t}.
    \end{equation}
\end{subequations}
More generally, without using the eigenstate property, Eq.~\eqref{eq:lloyd} gives $\bar{S}_{\mathrm{eff}}(t)=e^{-wt}S_{\mathrm{eff}}(t; w=0)$.
This form holds for any hopping matrix and any boundary condition.
The hopping amplitude $V$ enters Eq.~\eqref{seq:cauchy_exact} only through the phase $e^{-iE_0t}$.
The decay rate $w+\kappa$ is independent of $V$, the dimensionality, and depends on $N$ only through $\kappa$.
This $V$-independence is reproduced at every Lie--Trotter order
[Eqs. \eqref{seq:S_LT1_averaged}, \eqref{seq:S_LT2_averaged}, \eqref{seq:S_LT3_averaged}], since the Cauchy characteristic function obeys $\phi(\tau_1)\phi(\tau_2)=\phi(\tau_1+\tau_2)$ for $\tau_{1,2}\ge 0$, and all coupling-dependent terms cancel. 
Within the Student's $t$ family this identity holds only at $\nu=1$, so for any $\nu\neq1$ the coupling enters the decay envelope.

Finally, Lloyd's theorem controls only the averaged retarded resolvent, and therefore only single-resolvent observables such as $S_{\mathrm{eff}}(t)$ and the absorption spectrum.
It does not apply to $\overline{|S_{\mathrm{eff}}(t)|^2}$, which involves products of retarded and advanced resolvents.
The advanced resolvent is analytic in the opposite half-plane of $\omega_j$, so no single contour closure is available.
This two-particle sector lies outside the exact result.

\subsection{Later-time fluorescence: derivation of the $t^{-3/2}$ law in $d$ dimensions} 
\label{sm:intermediate_time_regime}

In this section we derive Eqs.~\eqref{eq:I_tail} and~\eqref{eq:C_amplitude} of the main text and generalize them to a $d$-dimensional hypercubic lattice with anisotropic nearest-neighbor couplings $V_a$ along the axes $a = 1, \dots, d$.
The lattice contains $N = L^d$ emitters with periodic boundary conditions.
As in the main text, the bright state is the fully symmetric single-excitation state
\begin{equation}
    \ket{W} = \frac{1}{\sqrt{N}} \sum_{k=1}^{N} \ket{k} .
    \label{eq:W_def_d}
\end{equation}
It is an eigenstate of the interaction operator,
\begin{equation}
    \hat{H}_{\mathrm{int}} \ket{W} = 2 \sum_{a=1}^{d} V_a \, \ket{W} .
\end{equation}
When all $V_a$ have the same sign, this eigenvalue lies at an edge of the spectrum of $\hat{H}_{\mathrm{int}}$, which spans the interval $\bigl[-2\sum_a |V_a|,\, 2\sum_a |V_a|\bigr]$.

We carry out the derivation in the eigenbasis of the emission-free Hamiltonian,
\begin{equation} \label{seq:emission_free_hamiltonian_spectrum}
    \left( \hat{H}_{\mathrm{dis}} + \hat{H}_{\mathrm{int}} \right) \ket{\alpha}
    = 
    E_\alpha \ket{\alpha} .
\end{equation}
Each eigenstate $\ket{\alpha}$ has a transition amplitude and an oscillator strength,
\begin{equation}
    x_\alpha = \sqrt{N} \, \braket{W | \alpha} , \qquad F_\alpha = x_\alpha^{2} .
    \label{eq:x_F_def}
\end{equation}
The emission-free Hamiltonian is real and symmetric, so the eigenvectors can be chosen such that every $x_\alpha$ is real.
With this normalization the oscillator strengths obey the sum rule $\sum_\alpha F_\alpha = N$.

Treating every eigenmode as decaying independently at the rate $\gamma_0 F_\alpha$, the intensity reduces to an incoherent sum of single-mode contributions,
\begin{equation} \label{seq:I_incoh}
    I(t) \simeq \frac{\gamma_0}{N} \sum_\alpha F_\alpha \, e^{-\gamma_0 F_\alpha t} .
\end{equation}
Since $\hat\rho_0 \propto \mathds{1}$ is diagonal in every basis, inter-mode coherences arise only from the emission-induced coupling $\gamma_0 x_\alpha x_\beta / 2$; summed over the absorption band of width $\Delta$, they produce the initial-transient drop, of relative size $\sim N\gamma_0/\Delta$.
Equation~\eqref{seq:I_incoh} neglects this coupling and therefore misses the initial transient.
For $\gamma_0 t \gg 1$, however, the strongly radiating modes that dominate the coupling have already emitted, and for the remaining modes, $F_\alpha \lesssim 1/(\gamma_0 t)$, the coupling changes the decay rates only at relative order $N\gamma_0/\Delta \ll 1$, so Eq.~\eqref{seq:I_incoh} holds.

We define the distribution of oscillator strengths,
\begin{equation}
    P(F) = \frac{1}{N} \Bigl\langle \sum_\alpha \delta(F - F_\alpha) \Bigr\rangle ,
\end{equation}
where $\langle \cdot \rangle$ denotes the disorder average.
Replacing the sum by an integral gives
\begin{equation} \label{eq:I_PF}
    I(t) \approx \gamma_0 \int_{0}^{\infty} \mathrm{d}F \, P(F) \, F \, e^{-\gamma_0 F t} .
\end{equation}
For the disorder-averaged intensity this replacement is exact.
For a single realization, it requires many eigenmodes in the window $F \lesssim 1/(\gamma_0 t)$ that dominates the integral, $N \int_0^{1/(\gamma_0 t)} P(F) \, \mathrm{d}F \gg 1$.
At later times the sum is governed by the few modes with the smallest $F_\alpha$, and the decay crosses over to the exponential $e^{-\gamma_0 F_{\min} t}$.
This sets the upper time limit of the intermediate regime.
For a finite ensemble of realizations, the same condition applies to the total number of weakly radiating modes in the ensemble, which limits the latest times accessible in the simulations below.

Equation~\eqref{eq:I_PF} shows that at intermediate times the intensity is governed by weakly radiating eigenmodes, i.e., by the behavior of $P(F)$ near $F = 0$.
This behavior follows from the resonant-pair approximation.
Consider two neighboring sites $i$ and $j$ along axis $a$, coupled by $V_a$, whose transition energies differ by $\delta = \omega_i - \omega_j$.
Suppose the pair is nearly resonant, $|\delta| \lesssim |V_a|$, while both sites are strongly detuned from their other neighbors.
The pair then hybridizes into two eigenstates localized on it,
\begin{subequations}
    \begin{equation}
        \ket{+} = \cos\theta \, \ket{i} + \sin\theta \, \ket{j} ,
    \end{equation}
    \begin{equation}
        \ket{-} = -\sin\theta \, \ket{i} + \cos\theta \, \ket{j} ,
    \end{equation}
    \begin{equation}
        \tan 2\theta = \frac{2 V_a}{\delta} ,
    \end{equation}
\end{subequations}
with transition amplitudes $x_\pm = \cos\theta \pm \sin\theta$.
Close to resonance, the symmetric combination is bright, $x_+ \simeq \sqrt{2}$ ($F_+ \simeq 2$), whereas the antisymmetric one is nearly dark,
\begin{equation}
    x_- \simeq \frac{\delta}{2\sqrt{2} \, V_a} , \qquad |\delta| \ll |V_a| .
\end{equation}
The amplitude of the dark combination is linear in the detuning and changes sign with it.
Since the distribution of $\delta$ is smooth at $\delta = 0$, the transition amplitudes have a finite probability density at $x = 0$, which we denote by $B$.
With $F = x^2$ and both signs of $x$ contributing, this gives
\begin{equation}
    P(F) \simeq \frac{B}{\sqrt{F}} , \qquad F \to 0 .
    \label{eq:PF_small}
\end{equation}
Substituting Eq.~\eqref{eq:PF_small} into Eq.~\eqref{eq:I_PF} yields
\begin{equation}
    I(t) \approx \gamma_0 B \int_0^\infty \mathrm{d}F \, \sqrt{F} \, e^{-\gamma_0 F t}
    = \frac{\sqrt{\pi}}{2} \, B \, \gamma_0 \, (\gamma_0 t)^{-3/2} .
    \label{eq:I_tail_SM}
\end{equation}

The density $B$ can be estimated from the probability of resonance, i.e., the probability that two neighboring emitters have nearly equal transition energies.
Let $p(\omega)$ be the distribution of the transition energies.
The detuning $\delta = \omega_i - \omega_j$ of two independent emitters then has the density
\begin{equation}
    p_\delta(\delta) = \int \mathrm{d}\omega \, p(\omega) \, p(\omega + \delta)
    \
    \underset{\delta \to 0}{\longrightarrow}
    \
    \int \mathrm{d}\omega \, p(\omega)^2 .
\end{equation}
A bond along axis $a$ is resonant, $|\delta| \lesssim |V_a|$, with probability $\simeq 2 |V_a| \, p_\delta(0)$.
Each resonant bond contributes one nearly dark eigenstate with $x_- \simeq \delta / (2\sqrt{2} \, V_a)$, and hence $2\sqrt{2} \, |V_a| \, p_\delta(0)$ to the density of $x$ at zero.
The lattice has $N$ bonds along each axis and $N$ eigenstates in total, so summing over all bonds gives
\begin{equation}
    B \simeq 2\sqrt{2} \sum_{a=1}^{d} |V_a| \int \mathrm{d}\omega \, p(\omega)^2 .
    \label{eq:B_estimate}
\end{equation}
Thus $B$ is proportional to the total nearest-neighbor coupling and to the probability of resonance between neighboring emitters; the lattice dimension enters only through the number $d$ of bond directions.
Substituting Eq.~\eqref{eq:B_estimate} into Eq.~\eqref{eq:I_tail_SM}, we obtain the intermediate-time asymptotics
\begin{equation}
    I(t) \approx \mathcal{C}_V[p] \, \gamma_0 \, (\gamma_0 t)^{-3/2} ,
    \label{seq:I_tail_final}
\end{equation}
with the amplitude
\begin{equation}
    \mathcal{C}_V[p] = \sqrt{2\pi} \, \Bigl( \sum_{a=1}^{d} |V_a| \Bigr) \int \mathrm{d}\omega \, p(\omega)^2 ,
    \label{eq:C_V_d}
\end{equation}
which reduces to Eq.~\eqref{eq:C_amplitude} of the main text for $d = 1$.
This estimate is derived to leading order in $|V_a|/w$, where $w$ is the width of $p(\omega)$, i.e., in the regime where resonant pairs are rare and do not overlap.
Its accuracy beyond this regime is tested numerically below.

We test Eq.~\eqref{seq:I_tail_final} numerically on one-, two- and three-dimensional lattices with isotropic couplings, $V_a = V$, and the same number of emitters, $N = 4096$ ($L = 4096$, $64$ and $16$, respectively).
The on-site transition energies are drawn independently from the Student's $t$ distribution with scale $w$ and tail index $\nu$ [Eq.~\eqref{eq:student_distribution}].
We take $\nu = 0.5$, $1$ (Cauchy) and $\nu \to \infty$ (Gaussian), and coupling-to-disorder ratios $V/w = 0.25$, $0.5$, $1$, $2$ and $4$.
In all cases the collective emission is weak, $N\gamma_0 \ll V, w$.
The intensity is computed exactly from the single-excitation dynamics, without the incoherent approximation~\eqref{seq:I_incoh}, and averaged over $64$ disorder realizations.

We fit the realization-averaged intensity $\bar{I}(t)$ in the intermediate regime, after the initial dephasing transient and before the late-time cutoff set by the finite number of weakly radiating modes, with
\begin{equation} \label{eq:I_fit}
    \bar{I}(t)
    =
    \gamma_0 \mathcal{C}_{\mathrm{fit}}
    (\gamma_0 t)^{-3/2}
    \Bigl( \frac{\gamma_0 t}{u_{\mathrm{p}}} \Bigr)^{\xi}
    \Bigl( 1 + \frac{c_1}{\gamma_0 t} \Bigr) .
\end{equation}
Here $\xi$ is the deviation of the decay exponent from $3/2$, $c_1$ accounts for the leading correction to the small-$F$ form~\eqref{eq:PF_small}, and the pivot $u_{\mathrm{p}}$ is chosen such that $\mathcal{C}_{\mathrm{fit}}$ and $\xi$ are statistically uncorrelated.
For $\xi \approx 0$ and $|c_1| \ll \gamma_0 t$, Eq.~\eqref{eq:I_fit} reduces to the form of Eq.~\eqref{seq:I_tail_final}, so $\mathcal{C}_{\mathrm{fit}}$ is the numerical counterpart of $\mathcal{C}_V[p]$.
The fit window is chosen separately for each $V/w$ within the intermediate regime.
We quantify the accuracy of Eq.~\eqref{seq:I_tail_final} by the exponent deviation $\xi$ and the amplitude ratio $\eta = \mathcal{C}_{\mathrm{fit}} / \mathcal{C}_V[p]$.
Table~\ref{tab:fitted_eta} lists both quantities for the three lattice dimensions and all combinations of $\nu$ and $V/w$.

\begin{table*}[t]
    \centering
    \caption{Fitted deviation $\xi$ of the decay exponent from $3/2$ and
    amplitude ratio $\eta=\mathcal{C}_{\mathrm{fit}}/\mathcal{C}_V[p]$ of the
    $(\gamma_0 t)^{-3/2}$ tail [Eq.~\eqref{eq:I_fit}] for different disorder
    parameters $\nu$, coupling strengths $V/w$, and lattice dimensions.
    The resonant-pair prediction is $\xi = 0$, $\eta = 1$
    [Eq.~\eqref{eq:C_V_d}]. Parentheses give the uncertainty in the last
    digit(s): for $\xi$, the bootstrap standard error; for $\eta$, the
    bootstrap standard error and the fit-window sensitivity combined in
    quadrature.}
    \label{tab:fitted_eta}
    \begin{tabular}{cccccccc}
        \toprule
        \multirow{2}{*}{$\nu$} &
        \multirow{2}{*}{$V/w$} &
        \multicolumn{3}{c}{$\xi$} &
        \multicolumn{3}{c}{$\eta$} \\
        \cmidrule(lr){3-5} \cmidrule(lr){6-8}
        & & $\quad$1D$\quad$ & $\quad$2D$\quad$ & $\quad$3D$\quad$
          & $\quad$1D$\quad$ & $\quad$2D$\quad$ & $\quad$3D$\quad$ \\
        \midrule
        \multirow{5}{*}{$0.5$}
        & 0.25 & $+0.001(7)$ & $-0.004(5)$ & $-0.002(4)$ & $1.19(2)$ & $1.25(2)$ & $1.24(1)$ \\
        & 0.5  & $+0.002(8)$ & $+0.001(5)$ & $-0.007(5)$ & $1.14(1)$ & $1.08(1)$ & $1.02(1)$ \\
        & 1    & $+0.006(7)$ & $+0.014(6)$ & $-0.002(5)$ & $1.04(2)$ & $0.87(1)$ & $0.78(1)$ \\
        & 2    & $+0.001(9)$ & $+0.007(8)$ & $+0.012(6)$ & $0.82(1)$ & $0.62(1)$ & $0.57(1)$ \\
        & 4    & $+0.008(7)$ & $+0.007(6)$ & $-0.008(5)$ & $0.61(1)$ & $0.44(1)$ & $0.39(1)$ \\
        \midrule
        \multirow{5}{*}{$1$}
        & 0.25 & $-0.007(6)$ & $+0.002(4)$ & $-0.001(4)$ & $1.21(2)$ & $1.26(1)$ & $1.22(1)$ \\
        & 0.5  & $-0.006(5)$ & $+0.002(5)$ & $-0.005(4)$ & $1.13(1)$ & $1.08(1)$ & $1.01(1)$ \\
        & 1    & $-0.011(7)$ & $-0.009(4)$ & $+0.003(4)$ & $0.99(1)$ & $0.88(1)$ & $0.81(1)$ \\
        & 2    & $+0.001(8)$ & $+0.005(6)$ & $+0.006(5)$ & $0.83(1)$ & $0.68(1)$ & $0.64(1)$ \\
        & 4    & $-0.006(5)$ & $-0.009(4)$ & $-0.003(4)$ & $0.68(1)$ & $0.52(1)$ & $0.48(1)$ \\
        \midrule
        \multirow{5}{*}{$\infty$}
        & 0.25 & $+0.002(5)$ & $-0.002(3)$ & $+0.001(2)$ & $1.23(1)$ & $1.22(1)$ & $1.15(1)$ \\
        & 0.5  & $-0.003(5)$ & $-0.003(4)$ & $+0.000(3)$ & $1.12(1)$ & $1.08(1)$ & $1.04(1)$ \\
        & 1    & $+0.002(5)$ & $+0.005(3)$ & $+0.001(3)$ & $1.05(1)$ & $1.01(1)$ & $1.01(1)$ \\
        & 2    & $-0.002(5)$ & $-0.003(3)$ & $-0.001(2)$ & $1.00(1)$ & $1.00(1)$ & $1.00(1)$ \\
        & 4    & $-0.003(4)$ & $+0.007(2)$ & $+0.018(2)$ & $1.01(1)$ & $0.99(1)$ & $0.97(1)$ \\
        \bottomrule
    \end{tabular}
\end{table*}

We first note three general features.
First, the $t^{-3/2}$ law itself is robust: $|\xi| \ll 1$ for all parameter sets, and statistically significant deviations occur only for Gaussian disorder at the largest coupling, $V/w = 4$, in two and three dimensions.
Second, since $\bar{I}(t)$ is computed without the approximations made above, $\eta$ tests the entire chain of approximations, i.e., the incoherent sum~\eqref{seq:I_incoh}, the small-$F$ form~\eqref{eq:PF_small} and the resonant-pair estimate~\eqref{eq:B_estimate}, and $\mathcal{C}_V[p]$ contains no adjustable parameter.
Third, $\mathcal{C}_V[p]\!\propto\!d \, V$ absorbs the trivial dependence on the coupling and on the lattice dimension, so any systematic variation of $\eta$ with $V/w$ or $d$ points to physics beyond isolated resonant pairs.

The amplitude ratio $\eta$ shows three distinct regimes.
At the weakest coupling, $V/w=0.25$, $\eta$ exceeds unity by about 20\%, almost independently of $\nu$ and $d$, so the predicted scaling with the number of bond directions is reproduced while the overall amplitude is underestimated. 
Longer-range resonant pairs, coupled through intermediate sites, do not account for this excess: their weight relative to nearest-neighbor pairs would vanish as $V/w\to0$ and grow with $d$, whereas the excess is largest at the smallest $V/w$ studied and nearly independent of $d$. 
We leave its origin open.
For Gaussian disorder, $\eta$ approaches unity already at $V/w \gtrsim 1$ and stays within a few percent of it in all dimensions, even though resonant pairs are no longer rare in this regime.
For heavy-tailed disorder, in contrast, $\eta$ decreases steadily below unity as $V/w$ grows, down to $\eta \approx 0.4$ for $\nu = 0.5$ in three dimensions.
The suppression grows with the lattice dimension. 
In two and three dimensions, it also grows with the tail weight. 
Overlap of resonant pairs could account for the first trend, but not the second. 
Each resonant pair has $2(2d-1)$ further neighbors. 
The probability that one of them is resonant with the pair grows with $d$. 
At equal $w$, however, this probability is largest for Gaussian disorder, which shows the best agreement.

Both trends at strong coupling can be understood from the opposite, weak-disorder limit $V\gg w$. 
Projecting the eigenvalue equation for
$\ket{\alpha}$ onto $\bra{W}$ 
and using
$\hat{H}_{\mathrm{int}}\ket{W}=E_0\ket{W}$, with $E_0=2\sum_a V_a$, gives the exact relation
\begin{equation}
    (E_\alpha-E_0)\,x_\alpha=\sum_{j}\omega_j\braket{j|\alpha} .
    \label{eq:x_identity}
\end{equation}
To leading order in $w/V$, the eigenstates are those of
$\hat{H}_{\mathrm{int}}$, 
which extend over the whole lattice. 
For Gaussian disorder, the right-hand side of Eq.~\eqref{eq:x_identity} is then a Gaussian variable with variance $w^2$, since $\sum_j\braket{j|\alpha}^2=1$, so $x_\alpha$  has the density $|E_\alpha-E_0|/(\sqrt{2\pi}\,w)$  at  $x_\alpha=0$. 
The spectrum of $\hat{H}_{\mathrm{int}}$ is centered at zero and $E_0$ lies at its edge, so averaging over the eigenstates gives $\langle|E_\alpha-E_0|\rangle=2\sum_a|V_a|$ and $B\simeq2\sum_a|V_a|/(\sqrt{2\pi}\,w)$. 
Since $\int p^2\,\mathrm{d}\omega=1/(2\sqrt{\pi}\,w)$ for Gaussian disorder, this coincides exactly with Eq.~\eqref{eq:B_estimate}, 
which explains why $\eta$ returns to unity at strong coupling for Gaussian disorder.
For heavy-tailed disorder, the variance of $\omega_j$ diverges, the right-hand side of Eq.~\eqref{eq:x_identity} is dominated by a few strongly detuned sites, and this estimate fails at any $V/w$. 
The difference is also seen in the absorption line (see next section). For Gaussian disorder, coupling narrows the line around $E_0$, so that, by the sum rule, most eigenstates lie outside it and are nearly dark. 
For Cauchy disorder, the line keeps its half-width $w$ for any $V$ and $d$, and for $\nu<1$ it broadens. 
The bright weight is then shared by more eigenstates, fewer of them are nearly dark, and $B$ grows more slowly with $dV/w$ than Eq.~\eqref{eq:B_estimate} predicts. 
This is consistent with the suppression of $\eta$ growing with $V/w$, $d$, and the tail weight.

\subsection{Finite-step Lie--Trotter approach to the absorption lineshape} \label{sm:absorption}

The optical response of an emitter ensemble confined to a volume much smaller than the wavelength is characterized by the \textit{absorption spectrum}~\cite{knapp1984:lineshapes, mukamel1995:principles}.
With frequencies measured relative to the bright-state energy $E_0$, we define
\begin{equation} \label{seq:absorption_spectrum}
    \mathcal{A}(\omega)
    =
    \sum_\alpha|\langle W|\alpha\rangle|^2
    \delta\!\left(\omega-(E_\alpha-E_0)\right),
\end{equation}
where $\ket{\alpha}$ and $E_\alpha$ are the eigenstates and eigenvalues of the
emission-free Hamiltonian $\hat H=\hat H_{\mathrm{dis}}+\hat H_{\mathrm{int}}$,
Eq.~\eqref{seq:emission_free_hamiltonian_spectrum}.

The sum is analogous to the density of states, but each eigenstate is weighted by its overlap with the bright state $\ket{W}$.
It is normalized as $\int\mathcal{A}(\omega)\,d\omega=\langle W|W\rangle=1$.
Like the other quantities in this work, $\mathcal{A}(\omega)$ depends on the disorder realization and has to be averaged over the joint distribution of the detunings of all emitters.
We denote this average by $\bar{\mathcal{A}}(\omega)$.

For independent Cauchy on-site disorder, Lloyd's exact result~\cite{lloyd1969:exactly} yields a Lorentzian disorder-averaged absorption spectrum $\bar{\mathcal{A}}(\omega)$ of half-width $w$, centered at $\omega=0$.
For general disorder distributions, a standard approach is the coherent-potential approximation (CPA)~\cite{soven1967:coherent, taylor1967:vibrational, velicky1968:singleSite}, which represents disorder through a self-consistent, energy-dependent effective medium.
Its self-consistency equation generally requires numerical solution.
Another approach, the averaged $T$-matrix approximation~\cite{elliott1974:theTheory}, uses a fixed reference medium; both approximations reproduce Lloyd's exact result for Cauchy disorder~\cite{kumar1973:coherent}.
Numerically, $\bar{\mathcal{A}}(\omega)$ can be evaluated by exact diagonalization, followed by averaging over disorder realizations.

We construct an alternative hierarchy of analytical approximations converging to $\bar{\mathcal{A}}(\omega)$, using its Fourier relation to the emission-free bright-state survival amplitude
$S(t)=\langle W|e^{-i\hat{H}t}|W\rangle$:
\begin{equation} \label{seq:fourier_transformation}
    \bar{\mathcal{A}}(\omega)
    =
    \frac{1}{2\pi}\int\limits_{-\infty}^{\infty}dt\,
    e^{i(\omega+E_0)t}\,\bar{S}(t).
\end{equation}
This relation follows from the spectral decomposition of $\hat H$ for each disorder realization and remains valid after disorder averaging by linearity.

In the main text, we show how the finite-$n$ Lie--Trotter approximation, Eq.~\eqref{eq:LT_approximation}, yields closed-form expressions for $\bar{S}(t)$.
These expressions are accurate within the time window $Vt/n\lesssim1$, in which each Trotter step is short compared with the inverse coupling.
Inserting them into Eq.~\eqref{seq:fourier_transformation} gives a closed-form estimate of $\bar{\mathcal{A}}(\omega)$.
Transforming the results for $\bar{S}(t)=\bar{S}_{\mathrm{eff}}(t;\gamma_0=0)$ from Eqs.~\eqref{seq:S_LT1_averaged}, \eqref{seq:S_LT2_averaged}, \eqref{seq:S_LT3_averaged}, we obtain the following approximations for $\bar{\mathcal{A}}(\omega)$:
\begin{subequations} \label{seq:A_LT}
    \begin{equation} \label{seq:A_LT1}
        \bar{\mathcal{A}}_{\mathrm{LT}}^{(1)}(\omega) = p(\omega),
    \end{equation}
    \begin{equation} \label{seq:A_LT2}
        \bar{\mathcal{A}}_{\mathrm{LT}}^{(2)}(\omega)
        =
        \bar{p}_2(\omega)
        +
        \big[g_{1/2}*(p-\bar{p}_2)\big]\big(\omega+\frac{E_0}{2}\big),
    \end{equation}
    \begin{equation} \label{seq:A_LT3}
    \begin{aligned}
        \bar{\mathcal{A}}_{\mathrm{LT}}^{(3)}(\omega)
        =
        \bar{p}_3(\omega)
        +
        2&\big[g_{1/3}*m_2\big]\left(\omega+\frac{E_0}{3}\right)
        +
        \\
        +
        &\big[g_{2/3}*m_2\big]\left(\omega+\frac{2E_0}{3}\right)
        +
        \\
        +
        &\big[g_{1/3}*g_{1/3}*m_3\big]\left(\omega+\frac{2E_0}{3}\right).
    \end{aligned}
    \end{equation}
\end{subequations}
Here, $[f*h](\omega)$ denotes convolution,
\begin{equation*}
    [f*h](\omega) 
    = 
    \int\limits_{-\infty}^{+\infty} \mathrm{d}\varepsilon\, f(\varepsilon)\, h(\omega-\varepsilon),
\end{equation*}
and $g_s(\omega)$ is the density of states of the interaction operator $\hat{H}_{\mathrm{int}}$, rescaled by the factor $s$:
\begin{equation*}
    g_s(\omega) = \frac{1}{s}\,g\Big(\frac{\omega}{s}\Big),
\end{equation*}
where $g(\omega)$ is the density of states of $\hat{H}_{\mathrm{int}}$, normalized to unity (see Fig.~\ref{fig1:concept_figure}(e) as an example for 1D).
The functions $\bar{p}_2$ and $\bar{p}_3$ are the distributions of the mean of 2 and 3 independent on-site energies, respectively:
\begin{align*}
    \bar{p}_2(\omega)
    &=
    2\,[p*p](2\omega)
    =
    2\int_{-\infty}^{+\infty}\mathrm{d}\varepsilon\, p(\varepsilon)\, p(2\omega-\varepsilon),
    \\
    \bar{p}_3(\omega)
    &=
    3\,[p*p*p](3\omega)
    \\
    &=
    3\int\limits_{-\infty}^{+\infty}\mathrm{d}\varepsilon_1
    \int\limits_{-\infty}^{+\infty}\mathrm{d}\varepsilon_2\,
    p(\varepsilon_1)\, p(\varepsilon_2)\, p(3\omega-\varepsilon_1-\varepsilon_2).
\end{align*}
The functions $m_2$ and $m_3$ are the connected (fluctuation) corrections that appear at third order,
\begin{align}
    m_2(\omega) &= \tilde{p}_3(\omega) - \bar{p}_3(\omega),
    \\
    m_3(\omega) &= p(\omega) - 3\,\tilde{p}_3(\omega) + 2\,\bar{p}_3(\omega),
\end{align}
where $\tilde{p}_3$ is the distribution of the weighted mean $(2\varepsilon_1+\varepsilon_2)/3$,
\begin{align}
    \tilde{p}_3(\omega)
    &=
    \int\mathrm{d}\varepsilon_1\,\mathrm{d}\varepsilon_2\, p(\varepsilon_1)\,p(\varepsilon_2)\,
    \delta\Big(\omega-\frac{2\varepsilon_1+\varepsilon_2}{3}\Big)
    \\
    &=
    3\int_{-\infty}^{+\infty}\mathrm{d}\varepsilon\, p(\varepsilon)\, p(3\omega-2\varepsilon).
\end{align}

Equations~\eqref{seq:A_LT} give the first three Lie--Trotter approximations to the disorder-averaged absorption spectrum $\bar{\mathcal{A}}(\omega)$.
Higher orders follow from the same procedure, but the number of terms grows quickly.
For our purposes, however, the first three orders suffice.
Starting from the bare disorder distribution, $\bar{\mathcal{A}}^{(1)}_{\mathrm{LT}}(\omega) = p(\omega)$, the successive orders already show the exchange narrowing ($\nu>1$) or broadening ($\nu<1$) of the absorption line~\cite{knapp1984:lineshapes, eisfeld2010:excitons, mobius2014:onedimensional}.

\begin{figure*}
    \centering
    \includegraphics[trim=0mm 0mm 0mm 0mm, clip,width=\linewidth]{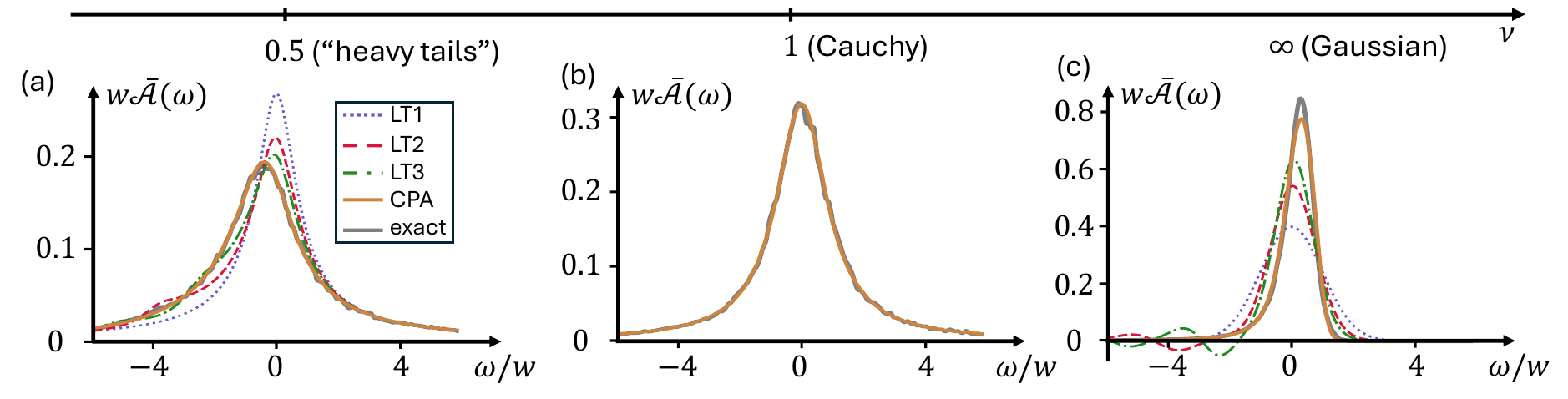}
    \caption{
        \textbf{Absorption spectrum of the 1D chain: Lie--Trotter and CPA approximations compared with exact numerics.}
        Disorder-averaged bright-state absorption spectrum $\bar{\mathcal{A}}(\omega)$ of a one-dimensional chain with periodic boundary conditions and i.i.d.\ Student's $t$ on-site disorder of width $w=V/2$ (i.e., $V/w=2$), for tail indices (a)~$\nu=0.5$, (b)~$\nu=1$ (Cauchy), and (c)~$\nu\to\infty$ (Gaussian).
        The frequency $\omega$ is measured from the bright-state energy $E_0=2V$.
        Dotted, dashed, and dash-dotted lines show the finite-$n$ Lie--Trotter estimates $\bar{\mathcal{A}}^{(n)}_{\mathrm{LT}}(\omega)$ with $n=1,2,3$ [Eqs.~\eqref{seq:A_LT}]; the solid orange line shows the coherent-potential approximation (CPA); the grey line shows exact diagonalization, averaged over disorder realizations.
    }
    \label{sm:fig:LT_based_absorption_spectrum}
\end{figure*}

To illustrate these approximations, Fig.~\ref{sm:fig:LT_based_absorption_spectrum} shows $\bar{\mathcal{A}}(\omega)$ for the 1D chain with periodic boundary conditions considered in the main text, for $\nu=0.5$, $\nu=1$ (Cauchy), and $\nu\to\infty$ (Gaussian).
We compare $\bar{\mathcal{A}}^{(n)}_{\mathrm{LT}}$ for $n=1,2,3$ with exact numerical results, obtained by full diagonalization, averaging over disorder realizations, and smoothing with a narrow Gaussian kernel, and with the CPA.

Figure~\ref{sm:fig:LT_based_absorption_spectrum} shows three regimes.
For the Cauchy distribution [Fig.~\ref{sm:fig:LT_based_absorption_spectrum}(b)], all curves coincide: since $\phi(k\tau)=\phi^k(\tau)$, every correction term in Eqs.~\eqref{seq:A_LT} vanishes, and each LT order reduces to $\bar{\mathcal{A}}^{(n)}_{\mathrm{LT}}(\omega)=p(\omega)$, which is Lloyd's exact result~\cite{lloyd1969:exactly}; CPA is exact in this case as well.
For $\nu=0.5$ [Fig.~\ref{sm:fig:LT_based_absorption_spectrum}(a)], the exact line is broader than the bare distribution, while for Gaussian disorder [Fig.~\ref{sm:fig:LT_based_absorption_spectrum}(c)] it is narrower.
In both cases, the second and third LT orders shift the spectrum from $p$ in the correct direction, so the exchange broadening for $\nu<1$ and narrowing for $\nu>1$ already appear at $n=2$.
Convergence toward the exact result is fast for $\nu=0.5$ and slower in the Gaussian case.
This is consistent with the validity window $Vt/n\lesssim1$: with heavy tails, $\bar{S}(t)$ decays within the window, whereas exchange narrowing extends the decay to times that low LT orders do not describe accurately.
The same truncation produces weak oscillations of $\bar{\mathcal{A}}^{(2,3)}_{\mathrm{LT}}$ on the low-frequency side of the main peak, which even become slightly negative, since a finite-$n$ Lie--Trotter product does not guarantee a positive spectrum.
At this disorder strength, CPA is quantitatively closer to the exact result than the low LT orders; for $\nu=0.5$ it is indistinguishable from it, including the shift of the peak to $\omega<0$, which the low LT orders do not capture.
The LT approach, however, gives the spectrum in closed form without a self-consistency loop, applies to any distribution $p(\omega)$ without a moment expansion, and makes the origin of narrowing and broadening explicit: it enters through the distributions $\bar{p}_n$ of the $n$-site mean energy.

\end{document}